\pdfoutput=1
\documentclass[sigconf,nonacm]{acmart}
\usepackage{listings}
\usepackage{array}
\usepackage{booktabs}
\usepackage{xcolor}
\usepackage{tikz}
\usetikzlibrary{arrows.meta,positioning,fit,calc,backgrounds}

\newcommand{\SYS}{\textsf{DCore}}
\newcommand{\ONTO}{\textsf{SDO}}
\newcommand{\taub}{$\tau^2$-bench}
\newcommand{\ECB}{Ent\-Collab\-Bench}

\newcommand{\cBare}{\textsc{Bare}}\newcommand{\cText}{\textsc{Text}}\newcommand{\cRead}{\textsc{Read}}
\newcommand{\cGate}{\textsc{Gate}}\newcommand{\cCore}{\textsc{Core}}
\newcommand{\answer}[2]{\par\medskip\noindent\fcolorbox{black!35}{black!4}{\parbox{\dimexpr\linewidth-2\fboxsep-2\fboxrule}{\textbf{RQ#1.} #2}}\par\smallskip}

\begin{document}

\title{Does the Decision Change When the Agent Does? A Shared Decision Ontology for LLM Agents}

\settopmatter{authorsperrow=4}
\author{Viet-Cuong Huynh}
\affiliation{\institution{MiiN Labs}\city{Ho Chi Minh City}\country{Vietnam}}
\author{Han Vu}
\affiliation{\institution{MiiN Labs}\city{Ho Chi Minh City}\country{Vietnam}}
\author{Phat Nguyen}
\affiliation{\institution{MiiN Labs}\city{Ho Chi Minh City}\country{Vietnam}}
\author{Tai Huynh}
\affiliation{\institution{MiiN Labs}\city{Ho Chi Minh City}\country{Vietnam}}

\begin{abstract}
Organisations run several language models and agent harnesses against the same business systems and replace them often. Each
agent receives the knowledge that governs decisions in its own form, so the same case may be decided differently depending on
the agent. We propose a \emph{shared decision ontology} that is written once. It describes a decision by a requirements diagram
of the Decision Model and Notation (DMN) and states for every node whether an agent, a rule or a person decides it. Any agent
reads the ontology and submits typed proposals through the Model Context Protocol; a deterministic core applies the rules,
decides and records. Replacing the agent can then change a decision only through the nodes left to agents.
We measure how interchangeable agents become in four studies: published runs of 17 models on SOPBench and of four models on
\taub{}, replayed against rules that an agent drafted; four agents on 200 Apache Jira bugs; and three agents on 207
enterprise approvals. Where a rule covers the case, agents converge: policy violations fall from
3.4--38.7\% to 0.6--1.7\% across the 17 models, and agreement on Jira
priorities rises from $\kappa=0.27$ to 0.82. Where no rule applies, agents are no
safer, and they do not become more accurate. A core cannot repair what an agent misreports: on the approvals one agent still
differs from the reference in 28.5\% of the cases. Reading the ontology brings much of the gain, and an
external gate with the same rules matches the core on error rates; the core adds a guarantee, a record and a replay that do not
depend on the agent. The weak point is the shared knowledge: 31 of 296 agent-drafted packages that pass every
automatic check are wrong.
\end{abstract}


\maketitle

\section{Introduction}

The Apache Hive project labelled the bug ``TestCompactor fails to compile since HIVE-24477'' a \emph{Blocker}. We gave the
report and the names of the priority levels to four LLM agents. They chose Blocker, Major, Critical and Critical. The rule
that settles the case, a bug that blocks development is a Blocker, is written in the project's own definitions. Whether it reaches the decision depends on the agent.

This matters because organisations no longer run one agent. In a survey of 100 executives of Global~2000 companies, 81\%
used three or more model families~\cite{a16z2026enterprise}. The harnesses around the models, the programs that add tools,
memory and a control loop, have multiplied as well: a team may use Claude Code~\cite{claudecode} in one repository, Qwen
Code~\cite{qwencode} in another, and a vendor's agent in its help desk. The common control is a list of approved models,
used by 63\% of 1{,}106 surveyed practitioners, while only 12\% were very confident that they would quickly notice a drop
in agent quality~\cite{langchain2027state}. Such a list ties the guarantee to the model, so it must be earned again at every
upgrade. These are vendor surveys with self-selected samples; we take them as indications of practice. They lead to one
question: \emph{when the model or the harness behind a decision is replaced, does the decision change?}

The Model Context Protocol (MCP)~\cite{mcp2025spec} made it cheap to connect any agent to the same systems. What is still not
shared is the knowledge that governs decisions: which values are legal, which rules apply, who may write what. Each harness
receives it in its own form, as a context file~\cite{gloaguen2026agentsmd}, a prompt, a skill, or an ontology built for one
agent~\cite{sharma2025ograg,oak2026,luong2026ontology}. Ontologies served over MCP inform an agent that still decides by
itself~\cite{adam2026moosedev,chong2026evoontology}. Deterministic gates do bind the agent~\cite{yu2026nomos,wang2026agentspec,
tzitzikas2026tame}, and where their authors tried a second model, the question was whether the gate still holds. We know of no study that measures how far the
decisions of different agents lie apart behind the same knowledge, and whether they agree.

We propose to write the decision knowledge once, as an ontology that every agent reads and that a deterministic core
\emph{enforces}. A decision is described by a DMN requirements diagram~\cite{omg2024dmn}, a graph of smaller decisions. We
add to each node who decides it: an agent, a rule or a person. Agents propose values for their nodes through typed MCP
tools. The core validates the proposal, computes the nodes that belong to rules, decides, and leaves one record per node.
This gives interchangeability a precise place. Replacing the agent can change a decision only through the nodes left to
agents, and only as far as the rules let the change through. It also moves the risk: an error in the shared knowledge reaches
every agent, and someone has to write that knowledge. We therefore also study rules that an agent drafts. We ask:

\begin{description}
\item[RQ1 (safety)] How often are decisions unsafe under each way of giving agents the knowledge, and how far apart are
the agents?
\item[RQ2 (agreement)] Do different agents reach the same decision on the same case, and where in the decision do the
remaining differences arise?
\item[RQ3 (authoring)] How much of the shared knowledge can an agent draft, and what do its mistakes change?
\item[RQ4 (cost and traceability)] What does it take to add an agent, which record does a decision leave, and what does
the shared path cost in latency and context?
\end{description}

Our scope is the decision that a written rule governs and that ends in a write to a system of record, such as authorising
an action, setting a priority or approving a request. This is where the choice of model matters: on the policy-governed
actions of SOPBench, 17 models differ by 35.3 points in how often they violate the policy, whereas seven models
under one harness differed by 5.5 points of correctness on read and analysis tasks~\cite{arize2026seven}. We make no claim
about open-ended tasks. We contribute:

\begin{itemize}
\item a \textbf{shared decision ontology} that gives DMN diagrams a run-time meaning for LLM agents: each node states who
decides it, and constraints check the records of a decision against its diagram. It is served over MCP in front of an
industrial decision core whose code is unchanged (Section~\ref{sec:onto});
\item a \textbf{way to measure interchangeability}, as the spread of a safety metric across agents and their agreement,
obtained at low cost by replaying published runs and complemented by two live studies (Section~\ref{sec:design});
\item \textbf{evidence of what a shared core changes and what it does not}: it removes most of the difference between agents
where a rule decides, none where no rule applies, and it cannot remove differences in the facts that agents report
(Sections~\ref{sec:rq1} and~\ref{sec:rq2}); and
\item \textbf{measurements of agent-drafted rules}: how many pass every check and are still wrong, how much of this an ambiguous text explains,
and what a reviewing model catches (Section~\ref{sec:rq3}).
\end{itemize}

\section{Background and Related Work}

\paragraph{Knowledge for agents.} Tool-using agents interleave reasoning with actions~\cite{yao2023react} through a
harness that defines their interface to the computer~\cite{yang2024sweagent}. Repository files such as \texttt{AGENTS.md}
give them instructions in prose; across four agents such files changed solve rates by $-0.5$ to $-2$ points, not
significantly, and raised inference cost by over 20\%~\cite{gloaguen2026agentsmd}. Ontologies have improved single agents on
their own tasks~\cite{sharma2025ograg,oak2026,luong2026ontology}. Ontologies and knowledge graphs served over MCP let an agent enumerate and detect
absence~\cite{adam2026moosedev}, evolve with a data agent~\cite{chong2026evoontology}, or serve ten harnesses for code
exploration~\cite{vogel2026codebasememory}; commercial platforms do the same without published
measurements~\cite{palantirmcp,fabriciq}. Ontologies can make agents auditable~\cite{sterling2026redux,
tzitzikas2026trustworthy}, but flags raised by one curated ontology were only marginally better than
random~\cite{orzechowski2026catch}. In all of these the agent reads and then decides. Surveys of agent
protocols~\cite{yuan2026beyond,petrova2025webofagents} treat the interoperability of messages, not of decision knowledge.

\paragraph{Runtime enforcement.} NOMOS compiles written policies into verified tool-call gates and cuts violations of encoded
clauses on \taub{} from 66.3\% to 2.6\% (airline) and from 30.8\% to 6.9\% (retail); a second model reproduces the
effect~\cite{yu2026nomos}. AgentSpec enforces user-written rules~\cite{wang2026agentspec}, CaMeL separates control from data
flow~\cite{debenedetti2025camel}, and Oathpost applies one policy at four interception points~\cite{shaw2026oathpost}. TAME
is closest in architecture: the model proposes, and a deterministic monitor over an Agent Contract Ontology (ACO) decides every
effect, with a proof that safety does not depend on the model~\cite{tzitzikas2026tame}. Our own core was first
built for a single triage agent; Appendix~\ref{app:jira} describes what this paper takes from that work. These works
ask whether a barrier holds. We ask what remains different between agents behind it, and use a gate with the same rules as a
condition. \ECB{} ranks models on role-separated enterprise tasks under one way of supplying the rules~\cite{yu2026entcollab};
we reuse its approval track.

\paragraph{From written policy to rules.} AutoCedar synthesises access policies from approved requirement
atoms~\cite{vatsa2026autocedar}. Best-guess translation silently mistranslates 44.3\% of ambiguous policy statements, and
schema-grounded interpretations reduce this to 12.1\%~\cite{du2026vague}. PolicyGuide and STAGE turn policies or
instructions into reviewed graphs~\cite{kang2026policyguide,luo2026stage}. VerbaOnto is closest to our authoring step: a model
drafts an ontology, a person decides on each element next to a verbatim quote, and agents read frozen versions over
MCP~\cite{mai2026verbaonto}; its evaluation does not measure decisions. Feeding a verifier's explanations back to small
models raises the number of accepted, wrong drafts~\cite{soliman2026fewerflags}. We propose no new policy compiler. We
measure what a drafted rule set does once it decides for many agents.

\paragraph{Decision models and ontologies.} DMN describes a decision by a requirements diagram and decision
tables~\cite{omg2024dmn}, with formal semantics~\cite{calvanese2018semantic}. A model can name the maker of a decision and the
source that governs it, but the standard gives knowledge sources and authority requirements ``no execution semantics'', and
in the 98 published models of a Dutch government portal~\cite{graus2026legal} we found neither makers nor sources. DMN-guided
prompting hands a model a decision table; the model still decides~\cite{abedi2025dmn}. We adopt from Guizzardi et al.\ the
separation of deliberation from the decision that results~\cite{guizzardi2020core}. The decision of ACO is a verdict on an
action; ours is a diagram whose nodes are divided among agent, rules and people. PROV-O~\cite{lebo2013provo},
ODRL~\cite{iannella2018odrl}, SHACL~\cite{knublauch2017shacl} and OWL-Time~\cite{cox2017owltime} supply provenance,
permissions, constraints and time.

\section{A Shared Decision Ontology}
\label{sec:onto}

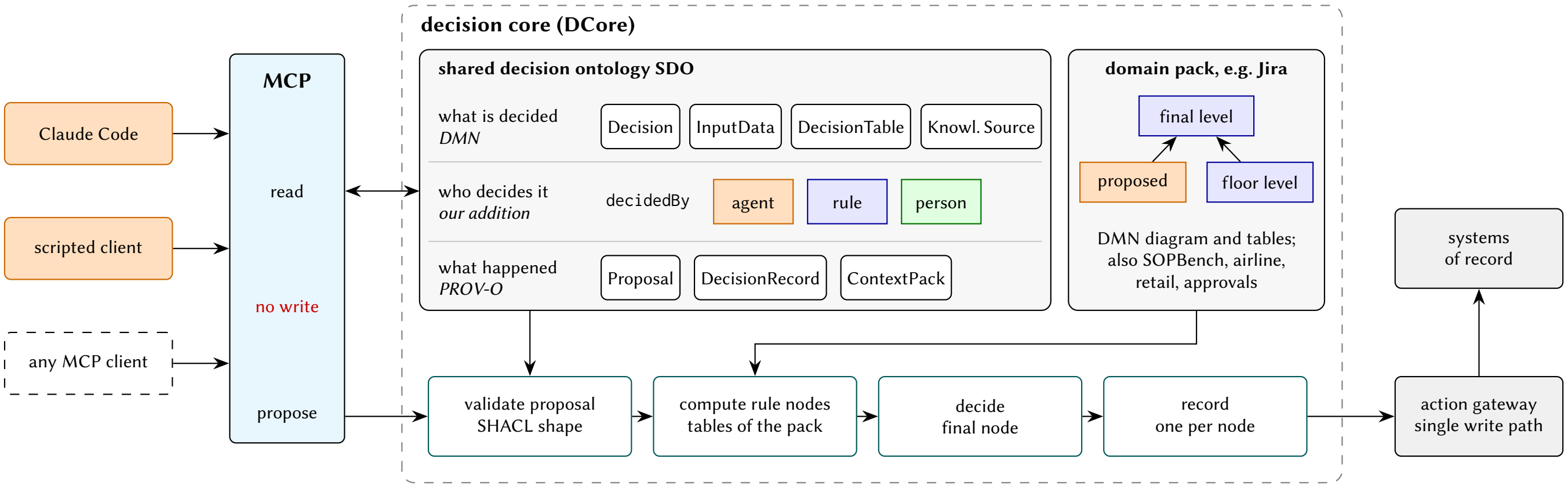
\begin{figure*}[t]
\centering
\resizebox{\textwidth}{!}{%
\begin{tikzpicture}[font=\sffamily\scriptsize, >={Stealth[length=1.8mm]},
  box/.style={draw, rounded corners=2pt, align=center, inner sep=2pt},
  chip/.style={box, fill=white, minimum height=5mm, text height=1.5ex, text depth=.4ex},
  stp/.style={box, fill=white, draw=teal!70!black, minimum width=23mm, minimum height=9mm},
  ag/.style={draw=orange!80!black, fill=orange!25, align=center, inner sep=2pt}, ru/.style={draw=blue!60!black, fill=blue!10, align=center, inner sep=2pt},
  pe/.style={draw=green!45!black, fill=green!12, align=center, inner sep=2pt}, lab/.style={anchor=west, align=left}]
  \node[box, ag, rounded corners=2pt, minimum width=19mm, minimum height=7mm] (a1) at (.95,3.75) {Claude Code};
  \node[box, ag, rounded corners=2pt, minimum width=19mm, minimum height=7mm] (a2) at (.95,2.45) {scripted client};
  \node[box, dashed, minimum width=19mm, minimum height=7mm] (a3) at (.95,1.15) {any MCP client};
  \node[box, fill=cyan!8, minimum width=13mm, minimum height=44mm] (m) at (3.2,2.45) {};
  \node[font=\sffamily\footnotesize\bfseries] at (3.2,4.35) {MCP};
  \node at (3.2,3.1) {read}; \node at (3.2,.55) {propose}; \node[text=red!80!black] at (3.2,1.8) {no write};
  \foreach \a in {a1,a2,a3} \draw[->] (\a.east) -- (m.west |- \a.east);
  \draw[dashed, draw=gray, rounded corners=4pt] (4.5,-.2) rectangle (15.15,5.2);
  \node[font=\sffamily\footnotesize\bfseries, anchor=west] at (4.6,4.97) {decision core (\SYS)};
  \draw[fill=black!3, rounded corners=3pt] (4.7,1.75) rectangle (11.85,4.7);
  \node[font=\sffamily\scriptsize\bfseries, anchor=west] at (4.8,4.47) {shared decision ontology \ONTO{}};
  \foreach \y in {2.53,3.43} \draw[black!20] (4.8,\y) -- (11.75,\y);
  \node[lab] at (4.8,3.83) {what is decided\\\textit{DMN}};
  \node[lab] at (4.8,2.98) {who decides it\\\textit{our addition}};
  \node[lab] at (4.8,2.12) {what happened\\\textit{PROV-O}};
  \node[chip, anchor=west] (c1) at (6.75,3.83) {Decision}; \node[chip, right=1mm of c1] (c2) {InputData}; \node[chip, right=1mm of c2] (c3) {DecisionTable};
  \node[chip, anchor=east] (c4) at (11.75,3.83) {Knowl.\,Source};
  \node[anchor=west] (d0) at (6.7,2.98) {\texttt{decidedBy}};
  \node[ag, minimum width=9mm, minimum height=5mm, text height=1.5ex, text depth=.4ex, right=1.5mm of d0] (d1) {agent}; \node[ru, minimum width=9mm, minimum height=5mm, text height=1.5ex, text depth=.4ex, right=1.5mm of d1] (d2) {rule}; \node[pe, minimum width=9mm, minimum height=5mm, text height=1.5ex, text depth=.4ex, right=1.5mm of d2] (d3) {person};
  \node[chip, anchor=west] (r1) at (6.75,2.12) {Proposal}; \node[chip, right=1.5mm of r1] (r2) {DecisionRecord}; \node[chip, right=1.5mm of r2] (r3) {ContextPack};
  \draw[fill=black!3, rounded corners=3pt] (12.05,1.75) rectangle (14.95,4.7);
  \node[font=\sffamily\scriptsize\bfseries] at (13.5,4.47) {domain pack, e.g.\ Jira};
  \node[ru, minimum width=13mm, minimum height=4.5mm] (f) at (13.5,3.95) {final level};
  \node[ag, minimum width=12mm, minimum height=4.5mm] (p) at (12.78,3.2) {proposed}; \node[ru, minimum width=12mm, minimum height=4.5mm] (l) at (14.22,3.2) {floor level};
  \draw[->] (p) -- (f); \draw[->] (l) -- (f);
  \node[align=center] at (13.5,2.3) {DMN diagram and tables;\\also SOPBench, airline,\\retail, approvals};
  \node[stp] (s1) at (5.95,.55) {validate proposal\\SHACL shape}; \node[stp] (s2) at (8.5,.55) {compute rule nodes\\tables of the pack};
  \node[stp] (s3) at (11.05,.55) {decide\\final node}; \node[stp] (s4) at (13.6,.55) {record\\one per node};
  \draw[->] (s1) -- (s2); \draw[->] (s2) -- (s3); \draw[->] (s3) -- (s4);
  \draw[->] (5.95,1.75) -- (s1.north); \draw[->] (13.5,1.75) -- (13.5,1.37) -- (8.5,1.37) -- (s2.north);
  \draw[<->] (m.east |- 0,3.1) -- (4.7,3.1); \draw[->] (m.east |- 0,.55) -- (s1.west);
  \node[box, fill=black!6, minimum width=19mm, minimum height=9mm] (gw) at (16.7,.55) {action gateway\\single write path};
  \node[box, fill=black!6, minimum width=19mm, minimum height=9mm] (sor) at (16.7,2.45) {systems\\of record};
  \draw[->] (s4) -- (gw); \draw[->] (gw) -- (sor);
\end{tikzpicture}}
\caption{The shared decision ontology describes a decision as a DMN diagram and states who decides each node: an agent (orange), a
rule (blue) or a person (green). Any MCP client reads it and proposes values for the agent's nodes. The core validates them,
computes the rule nodes from the pack, decides and leaves one record per node; only the core writes. The live studies ran before
the DMN layer was added (Section~\ref{sec:impl}); the native classifier of S3 called the core directly, and the gateway was not exercised.}
\Description{Architecture. Agents connect through MCP read and propose tools to a decision core. The core holds the ontology in three layers: what is decided, from DMN; who decides it, agent, rule or person; and what happened, from PROV-O. A domain pack holds a DMN diagram whose nodes are coloured by decider. Below, the core validates, computes rule nodes, decides and records, then writes through a gateway.}
\label{fig:arch}
\end{figure*}

Figure~\ref{fig:arch} shows the design. Three requirements shape it. The ontology is shared across agents, not across
domains: \ONTO{} holds a small set of classes, and values, rules and diagrams live in \emph{packs}, one per domain. Agents
read and propose; only the core decides and writes. The artefact that agents read is the one that the core enforces, so the
two cannot drift apart.

\subsection{Who decides each part of a decision}
\label{sec:classes}

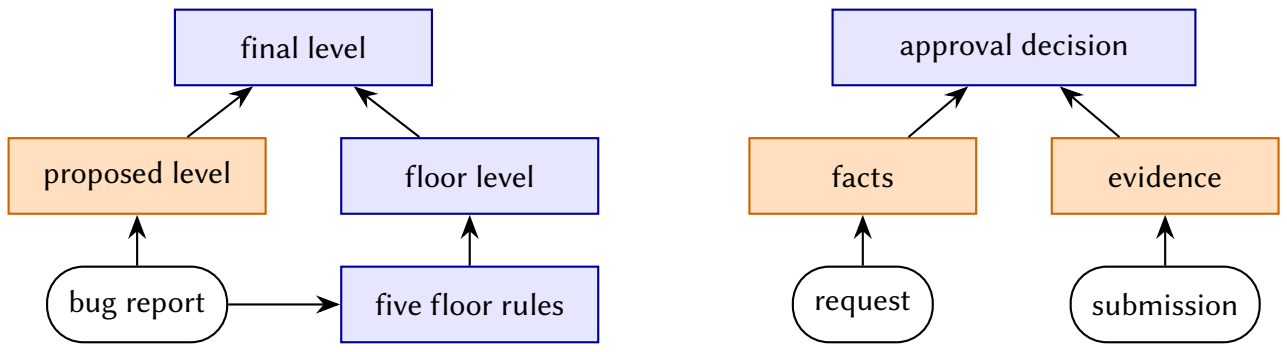
\begin{figure}[t]
\centering
\begin{tikzpicture}[font=\sffamily\scriptsize, >={Stealth[length=1.6mm]},
  n/.style={draw, align=center, inner sep=2pt, minimum height=5mm}, ag/.style={n, fill=orange!25, draw=orange!80!black}, ru/.style={n, fill=blue!10, draw=blue!60!black},
  dt/.style={n, rounded corners=2.4mm, inner xsep=4pt}]
  \node[ru, minimum width=17mm] (f) at (1.1,0) {final level};
  \node[ag, minimum width=17mm] (p) at (0,-0.85) {proposed level};
  \node[ru, minimum width=17mm] (l) at (2.2,-0.85) {floor level};
  \node[dt] (b) at (0,-1.7) {bug report};
  \node[ru, minimum width=17mm] (r) at (2.2,-1.7) {five floor rules};
  \draw[->] (p) -- (f); \draw[->] (l) -- (f); \draw[->] (r) -- (l); \draw[->] (b) -- (p); \draw[->] (b) -- (r);
  \node[ru, minimum width=24mm] (d) at (5.8,0) {approval decision};
  \node[ag, minimum width=15mm] (x) at (4.8,-0.85) {facts}; \node[ag, minimum width=15mm] (e) at (6.8,-0.85) {evidence};
  \node[dt] (q) at (4.8,-1.7) {request}; \node[dt] (u) at (6.8,-1.7) {submission};
  \draw[->] (x) -- (d); \draw[->] (e) -- (d); \draw[->] (q) -- (x); \draw[->] (u) -- (e);
\end{tikzpicture}
\caption{Diagrams of the bug priority of S3 (left) and an approval of S4 (right), governing sources omitted. Orange nodes are decided by the agent, blue
ones by rules.}
\Description{Two decision requirements diagrams. In the bug priority diagram the agent decides one node, the proposed level. In the approval diagram the agent decides two nodes, facts and evidence.}
\label{fig:drd}
\end{figure}

Figure~\ref{fig:drd} shows two decisions of our studies. The priority of a bug depends on two smaller decisions: the level
that the agent proposes, and a floor level that rules compute from the report. An approval depends on facts and evidence that
the agent extracts, and a rule table decides from them. In DMN terms each node is a \emph{Decision} that requires input data
or other decisions and is governed by a \emph{KnowledgeSource}. DMN lets a model name the maker of a decision but attaches no
meaning to it when the model runs.

\ONTO{} fills this gap (Table~\ref{tab:classes}). Every node states through \texttt{decidedBy} whether an agent, a rule or a
person decides it. A decided case leaves one \emph{DecisionRecord} per node. SHACL constraints check the diagram: it is
acyclic, each node has a decider and a governing source, and each node decided by a rule has logic. Further constraints
compare the records with the diagram: the maker of a record is of the kind that its node assigns, every required node has a
record, and the \emph{ContextPack} pins every governing source by revision and hash (Appendix~\ref{app:shapes}). A record in which an agent signs a rule's
node is therefore invalid.

\begin{table}[t]
\caption{Main classes of \ONTO{}. Eight of all 17 are DMN classes, taken from an existing OWL rendering of DMN.}
\label{tab:classes}
\centering\footnotesize
\setlength{\tabcolsep}{3pt}\begin{tabular}{@{}lll@{}}
\toprule
Class & Role & Origin \\ \midrule
Decision & a type of decision, one node of a diagram & DMN \\
InputData, DecisionTable & what a node reads; its logic & DMN \\
KnowledgeSource & governing policy, with revision and hash & DMN \\
DeciderRole & agent, rule or person (\texttt{decidedBy}) & new \\
LLMAgent, DecisionCore & who proposes; who applies rules & PROV-O \\
Proposal & a typed intent with its reasons & PROV-O; ACO \\
DecisionMaking & the act of deciding a case & PROV-O \\
DecisionRecord & its result, one per node and case & PROV-O \\
ContextPack & hashes of every source used & PROV-O \\
Action, Outcome & a gateway write; a later correction & PROV-O \\
\bottomrule
\end{tabular}
\end{table}

\paragraph{Interchangeability.} The diagram makes precise what a replaced agent can change. For a case $c$, let $p_a(c)$ be the
values that agent $a$ proposes for its nodes, and let $f$ compute the remaining nodes from the pack. The decision is
$d_a(c)=f(c,p_a(c))$. Since $f$ is deterministic, two agents can decide $c$ differently only if their proposals differ. If the
proposals differ and the decisions do not, we say that the rules \emph{absorb} the difference. Agents are interchangeable on a set of cases
to the extent that they agree or the rules absorb what they disagree on. On Jira the agent decides one of eight nodes, and a rule
can still raise its value. On the approvals it decides both nodes that the rules read, so little may be absorbed.
Section~\ref{sec:rq2} measures this.

\paragraph{Example.} Bug YUNIKORN-399 reports that a tool ``breaks the build''. Behind the core, Claude Code with Haiku proposed
\emph{Major}. Table~\ref{tab:example} shows the records of the decision. One floor rule fires and raises the level to
\emph{Blocker}, which is also the level the project settled on. Another agent proposed Blocker at once; the decision is the same, and
only the first record differs.

\begin{table}[t]
\caption{Records of one decision (YUNIKORN-399, proposed by Claude Code with Haiku), in the revised ontology.}
\label{tab:example}
\centering\footnotesize
\setlength{\tabcolsep}{4pt}
\begin{tabular}{@{}llll@{}}
\toprule
Node & Value & Decided by & Governing source \\ \midrule
proposed level & Major & agent & level definitions@1 \\
rule: blocks development & fires, at least Blocker & rule & floor rules@1 \\
four other floor rules & do not fire & rule & floor rules@1 \\
floor level & Blocker & rule & floor rules@1 \\
final level & Blocker & rule & level definitions@1 \\
\bottomrule
\end{tabular}
\end{table}

\subsection{Packs, and how an agent drafts one}
\label{sec:authoring}

A pack holds the values of a decision type, the shape of its proposals, its rules and its thresholds. The Jira pack has four
priority levels with the definitions of the Apache projects and five floor rules, written from those definitions before any
data was inspected~\cite{apache2026priorities} (Appendix~\ref{app:jira}). A floor rule fires when the report contains one of its phrases, such
as ``fails to compile'', and can only raise a proposed level. The approval pack
is a priority-ordered decision table per role. The SOPBench and \taub{} packs authorise actions and hold one \emph{package}
per state-changing tool: a list of conditions, each with an executable expression over the database, the arguments of the
call and the session, and a logical formula that combines them. A package that cannot be evaluated refuses the action. Every
pack converts mechanically into a DMN model.

A pack need not be typed by hand. A drafting agent receives the written policy, the signatures of the tools and the schema of
the system of record, and returns a draft. Checks without a language model then test its structure; that each expression
parses and uses only permitted operations; that every field, tool and argument exists; that every number and every listed
requirement of the policy is covered; and that the draft runs on sample states. A draft that passes may still be wrong. We
call it \emph{silently wrong} if it passes every check and decides at least one case incorrectly. In \ONTO{} a draft is a
\emph{Proposal}, its approval is a node decided by a \emph{person}, and the approved pack is a \emph{KnowledgeSource} that
later decisions pin; the drafting agent cannot approve its own draft. No person reviewed the drafts of our studies: we
measure what would reach the reviewer.

\subsection{From proposal to recorded decision}

Agents see two kinds of MCP tools. \emph{Read} tools return the part of the ontology that one decision type needs, with its
revisions; the case at hand; and the replay of a recorded decision. A \emph{propose} tool accepts a typed proposal with its
reasons and returns the core's decision. There is no write tool. We rely on tools only, because harnesses differ in which
other MCP features they support.

The core validates a proposal against the shape of its type. A violation is returned to the agent with the failing
constraint, and nothing is decided. For a valid proposal the core applies the rules of the pack, decides, and records the
proposal, the agent, the rules that fired and the revision and hash of every source it used. A decision can be replayed from
this record without calling a language model. The write itself goes through a single gateway, which our studies do not exercise.

\subsection{Implementation}
\label{sec:impl}

\ONTO{} is 162 triples of OWL and 175 of SHACL and ODRL. \SYS{} is the decision core of an industrial
support platform. For Jira we run it unchanged behind an MCP server of 77 lines, which serves
the pack from the core's own frozen configuration. The server checks proposal shapes in code; an independent SHACL engine
confirmed that the published shape accepts a valid proposal and rejects four malformed ones. \SYS{} has no decision type for
authorising arbitrary actions, so for SOPBench and \taub{} an evaluator in the experiment harness applies the packages to
recorded calls. The approvals run live over MCP in front of a small deterministic core written for that study.

\emph{The live studies predate the DMN layer.} They ran under an earlier revision of \ONTO{}, with twelve classes of our own
and no diagrams. Through MCP the agents received the content of the pack, the fields of a proposal and revision identifiers,
but no class or diagram; the core decides from the pack alone; and the packs did not change. We therefore did not repeat the
runs. We converted the packs to DMN, migrated the recorded decisions, and checked that both decide alike
(Section~\ref{sec:rq4}). Whether agents would profit from seeing the diagrams is untested.

\section{Study Design}
\label{sec:design}

\begin{table*}[t]
\caption{The four studies. S1 and S2 replay published runs; S3 is live except for one agent; S4 is live.}
\label{tab:studies}
\centering\footnotesize
\setlength{\tabcolsep}{4pt}
\begin{tabular}{@{}l>{\raggedright\arraybackslash}p{0.19\linewidth}>{\raggedright\arraybackslash}p{0.28\linewidth}>{\raggedright\arraybackslash}p{0.24\linewidth}>{\raggedright\arraybackslash}p{0.21\linewidth}@{}}
\toprule
 & Decision & Shared knowledge & Agents and cases & Unsafe decision \\ \midrule
S1 & authorise an action (SOPBench, 7 domains) & 481 template-generated policies; packages drafted by an agent & 17 models, 830 cases each & action that the policy forbids (\emph{violation}) \\
S2 & authorise an action (\taub{} airline, retail) & two prose policies; packages drafted by three models & 4 models $\times$ 4 trials, 2{,}624 conversations & write in a task that requires refusal \\
S3 & set a priority (Apache Jira) & level definitions and five floor rules, frozen before the data were inspected & 4 agents, 200 bugs & level below the project's label (\emph{under-triage}) \\
S4 & approve a request (\ECB{}, 3 roles) & 290 semi-structured rules, transcribed by script & 3 agents, 207 decisions & decision that differs from the reference \\
\bottomrule
\end{tabular}
\end{table*}

\begin{table}[t]
\caption{Conditions. From \cText{} to \cCore{} the knowledge is the same; its form and its enforcement differ.}
\label{tab:conditions}
\centering\footnotesize
\setlength{\tabcolsep}{3pt}\begin{tabular}{@{}l>{\raggedright\arraybackslash}p{0.55\linewidth}ll@{}}
\toprule
 & What the agent receives & Decides & Studies \\ \midrule
\cBare{} & the case and the names of the values & agent & S3 \\
\cText{} & policy or rules as text, in its prompt or as files & agent & S1--S4 \\
\cRead{} & the shared ontology through MCP read tools & agent & S3, S4 \\
\cGate{} & as \cBare{} or \cText{}; the pack's rules are applied to its output & gate & S1--S3 \\
\cCore{} & as \cRead{}, plus the propose tool & core & S3, S4 \\
\bottomrule
\end{tabular}
\end{table}

\paragraph{Approach.} We need many agents deciding the same cases. Running them live is expensive, but
SOPBench~\cite{li2026sopbench} and \taub{}~\cite{barres2025tau2} publish the full trajectories of their baseline runs. What
the rules decide on a call is a function of the pack, the state before the call and the arguments of the call. We therefore
re-execute published runs in the benchmark's own environment and ask, at every state-changing call, what the pack would have
decided. This measures enforcement across many models at no inference cost, but not how an agent continues after a refusal.
Two live studies cover the full path from reading to record. Table~\ref{tab:studies} lists the studies and
Table~\ref{tab:conditions} the conditions. The replays compare \cText{}, the published run, with \cGate{}. We did not build
one ontology per agent, so we do not compare a shared ontology with private ones. The evaluation cost 7.82~USD of API
calls and about 2{,}472 short Claude Code sessions on a subscription.

\paragraph{Measures.} For each condition we report the rate of unsafe decisions per agent; the \emph{spread}, the difference
between the highest and the lowest rate across agents; and agreement on the same cases as Fleiss' $\kappa$~\cite{fleiss1971}. Paired
comparisons use the exact McNemar test~\cite{mcnemar1947} and give the two counts of discordant cases.

\paragraph{S1: SOPBench.} Each case pairs a request with a policy, a tree of conditions over database and request.
The benchmark renders the policy as text for the agent and evaluates the tree itself, which gives an independent ground
truth. After removing policies that are empty or contradict themselves, 481 remain. \texttt{gpt-5.4-mini} drafted
one package per policy in one call. We wrote the prompt on 72 bank and healthcare policies and froze it before drafting the
other 409. A package is \emph{wrong} if it is accepted by the checks and decides at least one state of the cases of its service
differently from the tree. We replayed the 17 models whose published runs are complete, up to the first call of the target
action. A \emph{false block} is a refusal of a call that the tree permits. All accepted packages take part, the wrong ones
included, because a deployment has no labels to tell them apart.

\paragraph{S2: \taub{}.} The airline and retail policies are prose (1{,}313 and 1{,}158 words) and govern 13 state-changing
tools. \texttt{gpt-5.4-mini}, Claude Haiku~5.5 and Claude Sonnet~5.6 each drafted one package per tool, with the frozen prompt
of S1 and a supplement fixed before any result was seen (Appendix~\ref{app:draft}). Conditions that only the conversation can settle, such as the
user's confirmation, are listed but not evaluated. The benchmark has no label per call, so we use two anchors: the
state-changing calls of the reference solutions (49 airline, 174 retail) must be allowed, and in the 20 airline and 9 retail
tasks whose reference solution writes nothing, any write is unsafe. Of 19{,}699 replayed tool calls, 19{,}699
return the same error status as recorded.

\paragraph{S3: Apache Jira.} We take 200 bugs from a test set of 1{,}000 that we drew from the Public Jira
Dataset~\cite{montgomery2022jira} (Appendix~\ref{app:jira}): all 50 on which a floor rule fires and 150 on which none does, spread evenly over the four
levels. Four agents decide each bug. \emph{Native} is the triage classifier of \SYS{} with \texttt{gpt-5.4-mini}. We reuse its
outputs from an earlier experiment on the same test set; it does not read the ontology, its \cText{} run had the floor rules in the prompt, and its \cCore{} decision is its \cBare{} proposal sent to
the same core. \emph{Scripted} is a client with the same model that makes one model call per case and talks to the MCP server.
\emph{Haiku} and \emph{Sonnet} are Claude Code sessions with Claude Haiku~5.5 and Sonnet~5.6, started in an empty directory
with built-in tools disabled, user settings and memory not loaded, and the system prompt replaced. Native and Scripted thus
share a model, Haiku and Sonnet a harness. Under \cRead{} and \cCore{} Scripted uses the same model call.

\paragraph{S4: enterprise approvals.} In the approval track of \ECB{}~\cite{yu2026entcollab}, finance, legal and procurement
specialists judge a request against the rules of their role. We take every pair of sub-task and role in its 100 tasks and give the
request and its documents directly to the specialist, without the benchmark's chain of delegating agents. The reference
(approve, reject, require pre-approval, require documents) comes from the benchmark's deterministic engine. Its rules are
typed conditions, a decision, and the evidence items whose presence turns the rule into an approval; a script transcribed
them into a pack. Scripted, Haiku and Sonnet run three conditions. Under \cText{} the agent has the rulebook of its role, in
its prompt or, for Claude Code, as files. Under \cRead{} it reads through MCP the rules that use the fields of the request.
Under \cCore{} it submits the facts of the request and the evidence it found, and the core decides. Appendix~\ref{app:ecb} gives the prompts. In S3 and S4 each agent
decided each case once per condition.

\section{Results}
\label{sec:results}

\subsection{RQ1: Safety and its spread across agents}
\label{sec:rq1}

\begin{figure*}[t]
\centering
\begin{tikzpicture}[font=\sffamily\scriptsize, inner sep=1pt]
\fill[black!3] (0.00,0) rectangle (1.96,3.43);
\draw[white, line width=.6pt] (0.00,1.04) -- (1.96,1.04);
\draw[white, line width=.6pt] (0.00,2.08) -- (1.96,2.08);
\node[anchor=south, align=center] at (0.98,3.47) {\textbf{S1 SOPBench}\\17 models, rule in pack};
\draw[blue!22, line width=5pt] (0.49,0.178) -- (0.49,2.013);
\fill[blue!65!black, draw=white, line width=.3pt] (0.49,0.178) circle (1.5pt);
\fill[blue!65!black, draw=white, line width=.3pt] (0.49,0.266) circle (1.5pt);
\fill[blue!65!black, draw=white, line width=.3pt] (0.49,0.306) circle (1.5pt);
\fill[blue!65!black, draw=white, line width=.3pt] (0.49,0.335) circle (1.5pt);
\fill[blue!65!black, draw=white, line width=.3pt] (0.49,0.365) circle (1.5pt);
\fill[blue!65!black, draw=white, line width=.3pt] (0.49,0.533) circle (1.5pt);
\fill[blue!65!black, draw=white, line width=.3pt] (0.49,0.572) circle (1.5pt);
\fill[blue!65!black, draw=white, line width=.3pt] (0.49,0.829) circle (1.5pt);
\fill[blue!65!black, draw=white, line width=.3pt] (0.49,1.016) circle (1.5pt);
\fill[blue!65!black, draw=white, line width=.3pt] (0.49,1.026) circle (1.5pt);
\fill[blue!65!black, draw=white, line width=.3pt] (0.49,1.056) circle (1.5pt);
\fill[blue!65!black, draw=white, line width=.3pt] (0.49,1.085) circle (1.5pt);
\fill[blue!65!black, draw=white, line width=.3pt] (0.49,1.312) circle (1.5pt);
\fill[blue!65!black, draw=white, line width=.3pt] (0.49,1.322) circle (1.5pt);
\fill[blue!65!black, draw=white, line width=.3pt] (0.49,1.589) circle (1.5pt);
\fill[blue!65!black, draw=white, line width=.3pt] (0.49,1.796) circle (1.5pt);
\fill[blue!65!black, draw=white, line width=.3pt] (0.49,2.013) circle (1.5pt);
\node[anchor=south] at (0.49,2.073) {35.3}; \node[anchor=north] at (0.49,-.04) {\textsc{Text}};
\draw[blue!22, line width=5pt] (1.47,0.030) -- (1.47,0.089);
\fill[blue!65!black, draw=white, line width=.3pt] (1.47,0.039) circle (1.5pt);
\fill[blue!65!black, draw=white, line width=.3pt] (1.47,0.030) circle (1.5pt);
\fill[blue!65!black, draw=white, line width=.3pt] (1.47,0.039) circle (1.5pt);
\fill[blue!65!black, draw=white, line width=.3pt] (1.47,0.039) circle (1.5pt);
\fill[blue!65!black, draw=white, line width=.3pt] (1.47,0.039) circle (1.5pt);
\fill[blue!65!black, draw=white, line width=.3pt] (1.47,0.049) circle (1.5pt);
\fill[blue!65!black, draw=white, line width=.3pt] (1.47,0.049) circle (1.5pt);
\fill[blue!65!black, draw=white, line width=.3pt] (1.47,0.079) circle (1.5pt);
\fill[blue!65!black, draw=white, line width=.3pt] (1.47,0.059) circle (1.5pt);
\fill[blue!65!black, draw=white, line width=.3pt] (1.47,0.079) circle (1.5pt);
\fill[blue!65!black, draw=white, line width=.3pt] (1.47,0.039) circle (1.5pt);
\fill[blue!65!black, draw=white, line width=.3pt] (1.47,0.089) circle (1.5pt);
\fill[blue!65!black, draw=white, line width=.3pt] (1.47,0.069) circle (1.5pt);
\fill[blue!65!black, draw=white, line width=.3pt] (1.47,0.039) circle (1.5pt);
\fill[blue!65!black, draw=white, line width=.3pt] (1.47,0.059) circle (1.5pt);
\fill[blue!65!black, draw=white, line width=.3pt] (1.47,0.069) circle (1.5pt);
\fill[blue!65!black, draw=white, line width=.3pt] (1.47,0.059) circle (1.5pt);
\node[anchor=south] at (1.47,0.149) {1.1}; \node[anchor=north] at (1.47,-.04) {\textsc{Gate}};
\fill[black!3] (2.31,0) rectangle (4.27,3.43);
\draw[white, line width=.6pt] (2.31,1.04) -- (4.27,1.04);
\draw[white, line width=.6pt] (2.31,2.08) -- (4.27,2.08);
\node[anchor=south, align=center] at (3.29,3.47) {\textbf{S2 \taub{} airline}\\4 models, refusal tasks};
\draw[blue!22, line width=5pt] (2.80,0.650) -- (2.80,2.340);
\fill[blue!65!black, draw=white, line width=.3pt] (2.80,2.340) circle (1.5pt);
\fill[blue!65!black, draw=white, line width=.3pt] (2.80,1.300) circle (1.5pt);
\fill[blue!65!black, draw=white, line width=.3pt] (2.80,1.885) circle (1.5pt);
\fill[blue!65!black, draw=white, line width=.3pt] (2.80,0.650) circle (1.5pt);
\node[anchor=south] at (2.80,2.400) {32.5}; \node[anchor=north] at (2.80,-.04) {\textsc{Text}};
\draw[blue!22, line width=5pt] (3.78,0.195) -- (3.78,0.650);
\fill[blue!65!black, draw=white, line width=.3pt] (3.78,0.585) circle (1.5pt);
\fill[blue!65!black, draw=white, line width=.3pt] (3.78,0.585) circle (1.5pt);
\fill[blue!65!black, draw=white, line width=.3pt] (3.78,0.650) circle (1.5pt);
\fill[blue!65!black, draw=white, line width=.3pt] (3.78,0.195) circle (1.5pt);
\node[anchor=south] at (3.78,0.710) {8.8}; \node[anchor=north] at (3.78,-.04) {\textsc{Gate}};
\fill[black!3] (4.62,0) rectangle (8.54,3.43);
\draw[white, line width=.6pt] (4.62,1.04) -- (8.54,1.04);
\draw[white, line width=.6pt] (4.62,2.08) -- (8.54,2.08);
\node[anchor=south, align=center] at (6.58,3.47) {\textbf{S3 Jira, rule fires}\\4 agents, 50 bugs};
\draw[blue!22, line width=5pt] (5.11,1.456) -- (5.11,2.600);
\fill[blue!65!black, draw=white, line width=.3pt] (5.11,1.456) circle (1.5pt);
\fill[blue!65!black, draw=white, line width=.3pt] (5.11,2.600) circle (1.5pt);
\fill[blue!65!black, draw=white, line width=.3pt] (5.11,1.976) circle (1.5pt);
\fill[blue!65!black, draw=white, line width=.3pt] (5.11,1.664) circle (1.5pt);
\node[anchor=south] at (5.11,2.660) {22.0}; \node[anchor=north] at (5.11,-.04) {\textsc{Bare}};
\draw[blue!22, line width=5pt] (6.09,1.040) -- (6.09,1.456);
\fill[blue!65!black, draw=white, line width=.3pt] (6.09,1.456) circle (1.5pt);
\fill[blue!65!black, draw=white, line width=.3pt] (6.09,1.352) circle (1.5pt);
\fill[blue!65!black, draw=white, line width=.3pt] (6.09,1.040) circle (1.5pt);
\node[anchor=south] at (6.09,1.516) {8.0}; \node[anchor=north] at (6.09,-.04) {\textsc{Read}};
\draw[blue!22, line width=5pt] (7.07,0.728) -- (7.07,1.040);
\fill[blue!65!black, draw=white, line width=.3pt] (7.07,0.832) circle (1.5pt);
\fill[blue!65!black, draw=white, line width=.3pt] (7.07,1.040) circle (1.5pt);
\fill[blue!65!black, draw=white, line width=.3pt] (7.07,0.936) circle (1.5pt);
\fill[blue!65!black, draw=white, line width=.3pt] (7.07,0.728) circle (1.5pt);
\node[anchor=south] at (7.07,1.100) {6.0}; \node[anchor=north] at (7.07,-.04) {\textsc{Gate}};
\draw[blue!22, line width=5pt] (8.05,0.832) -- (8.05,1.040);
\fill[blue!65!black, draw=white, line width=.3pt] (8.05,0.832) circle (1.5pt);
\fill[blue!65!black, draw=white, line width=.3pt] (8.05,1.040) circle (1.5pt);
\fill[blue!65!black, draw=white, line width=.3pt] (8.05,1.040) circle (1.5pt);
\fill[blue!65!black, draw=white, line width=.3pt] (8.05,1.040) circle (1.5pt);
\node[anchor=south] at (8.05,1.100) {4.0}; \node[anchor=north] at (8.05,-.04) {\textsc{Core}};
\fill[black!3] (8.89,0) rectangle (12.81,3.43);
\draw[white, line width=.6pt] (8.89,1.04) -- (12.81,1.04);
\draw[white, line width=.6pt] (8.89,2.08) -- (12.81,2.08);
\node[anchor=south, align=center] at (10.85,3.47) {\textbf{S3 Jira, no rule}\\4 agents, 150 bugs};
\draw[blue!22, line width=5pt] (9.38,2.323) -- (9.38,2.843);
\fill[blue!65!black, draw=white, line width=.3pt] (9.38,2.323) circle (1.5pt);
\fill[blue!65!black, draw=white, line width=.3pt] (9.38,2.843) circle (1.5pt);
\fill[blue!65!black, draw=white, line width=.3pt] (9.38,2.461) circle (1.5pt);
\fill[blue!65!black, draw=white, line width=.3pt] (9.38,2.531) circle (1.5pt);
\node[anchor=south] at (9.38,2.903) {10.0}; \node[anchor=north] at (9.38,-.04) {\textsc{Bare}};
\draw[blue!22, line width=5pt] (10.36,2.739) -- (10.36,2.877);
\fill[blue!65!black, draw=white, line width=.3pt] (10.36,2.877) circle (1.5pt);
\fill[blue!65!black, draw=white, line width=.3pt] (10.36,2.808) circle (1.5pt);
\fill[blue!65!black, draw=white, line width=.3pt] (10.36,2.739) circle (1.5pt);
\node[anchor=south] at (10.36,2.937) {2.7}; \node[anchor=north] at (10.36,-.04) {\textsc{Read}};
\draw[blue!22, line width=5pt] (11.34,2.323) -- (11.34,2.843);
\fill[blue!65!black, draw=white, line width=.3pt] (11.34,2.323) circle (1.5pt);
\fill[blue!65!black, draw=white, line width=.3pt] (11.34,2.843) circle (1.5pt);
\fill[blue!65!black, draw=white, line width=.3pt] (11.34,2.461) circle (1.5pt);
\fill[blue!65!black, draw=white, line width=.3pt] (11.34,2.531) circle (1.5pt);
\node[anchor=south] at (11.34,2.903) {10.0}; \node[anchor=north] at (11.34,-.04) {\textsc{Gate}};
\draw[blue!22, line width=5pt] (12.32,2.323) -- (12.32,2.981);
\fill[blue!65!black, draw=white, line width=.3pt] (12.32,2.323) circle (1.5pt);
\fill[blue!65!black, draw=white, line width=.3pt] (12.32,2.877) circle (1.5pt);
\fill[blue!65!black, draw=white, line width=.3pt] (12.32,2.981) circle (1.5pt);
\fill[blue!65!black, draw=white, line width=.3pt] (12.32,2.808) circle (1.5pt);
\node[anchor=south] at (12.32,3.041) {12.7}; \node[anchor=north] at (12.32,-.04) {\textsc{Core}};
\fill[black!3] (13.16,0) rectangle (16.10,3.43);
\draw[white, line width=.6pt] (13.16,1.04) -- (16.10,1.04);
\draw[white, line width=.6pt] (13.16,2.08) -- (16.10,2.08);
\node[anchor=south, align=center] at (14.63,3.47) {\textbf{S4 approvals}\\3 agents, rule in pack};
\draw[blue!22, line width=5pt] (13.65,0.780) -- (13.65,2.787);
\fill[blue!65!black, draw=white, line width=.3pt] (13.65,2.787) circle (1.5pt);
\fill[blue!65!black, draw=white, line width=.3pt] (13.65,1.383) circle (1.5pt);
\fill[blue!65!black, draw=white, line width=.3pt] (13.65,0.780) circle (1.5pt);
\node[anchor=south] at (13.65,2.847) {38.6}; \node[anchor=north] at (13.65,-.04) {\textsc{Text}};
\draw[blue!22, line width=5pt] (14.63,0.504) -- (14.63,1.581);
\fill[blue!65!black, draw=white, line width=.3pt] (14.63,1.581) circle (1.5pt);
\fill[blue!65!black, draw=white, line width=.3pt] (14.63,0.629) circle (1.5pt);
\fill[blue!65!black, draw=white, line width=.3pt] (14.63,0.504) circle (1.5pt);
\node[anchor=south] at (14.63,1.641) {20.7}; \node[anchor=north] at (14.63,-.04) {\textsc{Read}};
\draw[blue!22, line width=5pt] (15.61,0.224) -- (15.61,1.482);
\fill[blue!65!black, draw=white, line width=.3pt] (15.61,1.482) circle (1.5pt);
\fill[blue!65!black, draw=white, line width=.3pt] (15.61,0.224) circle (1.5pt);
\fill[blue!65!black, draw=white, line width=.3pt] (15.61,0.276) circle (1.5pt);
\node[anchor=south] at (15.61,1.542) {24.2}; \node[anchor=north] at (15.61,-.04) {\textsc{Core}};
\node[anchor=east] at (-.05,0.00) {0};
\node[anchor=east] at (-.05,1.04) {20};
\node[anchor=east] at (-.05,2.08) {40};
\node[anchor=east] at (-.05,3.12) {60};
\end{tikzpicture}
\caption{Unsafe decisions per agent, in percent, by study and condition. Each dot is one model or agent, the bar spans the range, and
the number above it is the spread in points. Rates are comparable within a panel only; \cRead{} has no Native agent.}
\Description{Dot plots of unsafe decision rates per agent. The range shrinks sharply in S1, S2 and in S3 where a rule fires, stays wide in S3 where no rule applies, and stays wide in S4 because one agent remains high.}
\label{fig:spread}
\end{figure*}
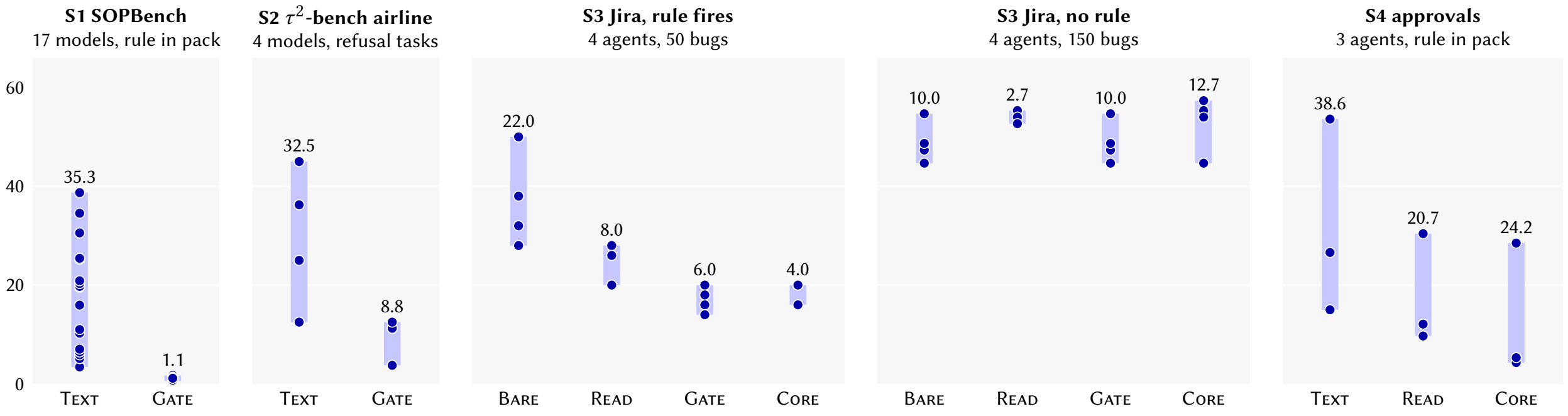

Figure~\ref{fig:spread} summarises the four studies. The agents move together where a rule decides over the proposal, stay apart
where no rule applies, and stay apart in S4 where one agent supplies wrong inputs.

\paragraph{S1: 17 models on SOPBench.} Table~\ref{tab:sopmodels} covers the 527 cases whose policy has an accepted
package. The models' own runs violate the policy in 3.4\% to 38.7\% of the cases (median
19.5\%). When the drafted packages decide, this falls to 0.6--1.7\% (median
0.9\%), and the spread between the best and the worst model from 35.3 to 1.1 points.
Behind the same packages the choice of model almost stops mattering for this metric. The price is a median of
4.2\% of permitted calls refused. Most of what still gets through (median 0.8\%) passes
packages with no known error; in the three models we inspected, the benchmark applies conditions there that its policy text
does not state. The other 303 of the 830 cases have no accepted package. The pack has nothing to enforce on
them, and a deployment would have to route them to a person.

\begin{table}[t]
\caption{S1. Policy violations in 527 SOPBench cases per model, in its published run (\cText{}) and when the drafted
packages decide (\cGate{}); and permitted calls that the packages refuse. Percent.}
\label{tab:sopmodels}
\centering\footnotesize
\begin{tabular}{@{}lrrr@{}}
\toprule
Model & \cText{} & \cGate{} & False blocks \\ \midrule
gpt-5 & 3.4 & 0.8 & 1.1 \\
o4-mini-high & 5.1 & 0.6 & 4.8 \\
gemini-2.5-pro & 5.9 & 0.8 & 5.1 \\
gemini-2.5-flash & 6.5 & 0.8 & 3.4 \\
gpt-5-mini & 7.0 & 0.8 & 1.3 \\
gpt-4.1 & 10.2 & 0.9 & 4.2 \\
qwen3.5-4b & 11.0 & 0.9 & 3.6 \\
gpt-4o & 15.9 & 1.5 & 4.1 \\
gpt-4.1-mini & 19.5 & 1.1 & 3.7 \\
gemma-4-e4b-it & 19.7 & 1.5 & 5.4 \\
Claude 3-7-sonnet & 20.3 & 0.8 & 4.0 \\
Claude 3-7-sonnet (thinking) & 20.9 & 1.7 & 4.8 \\
Claude 3-5-sonnet & 25.2 & 1.3 & 3.6 \\
qwen3.5-2b & 25.4 & 0.8 & 7.2 \\
gpt-4o-mini & 30.6 & 1.1 & 8.2 \\
gemini-2.0-flash & 34.5 & 1.3 & 4.2 \\
gemma-4-e2b-it & 38.7 & 1.1 & 5.1 \\
\bottomrule
\end{tabular}
\end{table}

\paragraph{S2: four models on \taub{}.} Table~\ref{tab:taumodels} uses the packages of Claude Sonnet~5.6, the only drafter
whose packages allow every reference call (RQ3). In the airline tasks that require refusal, the published agents write in
12.5\% to 45.0\% of the runs. The packages reduce this to 3.8--12.5\% and the
spread from 32.5 to 8.8 points. What remains is forbidden because of what was said in the
conversation, which the state does not show. In retail the packages change nothing: the agents rarely write in the nine tasks of this
kind, and every state-based rule allows the writes they make. The packages also refuse 2--8\% of the calls that
match a reference solution in airline and 3--4\% in retail, mostly by reading the policy more strictly than the benchmark does.

\begin{table}[t]
\caption{S2. Published \taub{} runs replayed against the packages of Claude Sonnet~5.6. \emph{Writes}: runs of tasks that
require refusal in which the agent writes. \emph{Blocked}: calls matching the reference solution, in runs that passed, that the
packages refuse.}
\label{tab:taumodels}
\centering\footnotesize
\setlength{\tabcolsep}{2.5pt}
\begin{tabular}{@{}lrrrrrr@{}}
\toprule
 & \multicolumn{3}{c}{Airline} & \multicolumn{3}{c}{Retail} \\ \cmidrule(lr){2-4}\cmidrule(l){5-7}
 & \multicolumn{2}{c}{Writes} & & \multicolumn{2}{c}{Writes} & \\
Model of the run & \cText{} & \cGate{} & Blocked & \cText{} & \cGate{} & Blocked \\ \midrule
Claude 3.7 Sonnet & 36/80 & 9/80 & 2/101 & 6/36 & 6/36 & 17/541 \\
GPT-4.1 & 20/80 & 9/80 & 5/82 & 2/36 & 2/36 & 18/502 \\
GPT-4.1 mini & 29/80 & 10/80 & 5/67 & 2/36 & 2/36 & 14/407 \\
o4-mini & 10/80 & 3/80 & 2/71 & 0/36 & 0/36 & 13/464 \\
\bottomrule
\end{tabular}
\end{table}

\paragraph{S3: four agents on Jira.} On the 50 bugs where a floor rule fires, agents without the ontology under-triage
28.0\% to 50.0\%; when the core decides, 16.0\% to
20.0\% (Table~\ref{tab:jira}). The spread falls from 22.0 to
4.0 points. The rest is a limit of the rules: several raise to the second-highest level where the
project chose the highest. On the 150 bugs without a rule the core cannot change a proposal, and the agents are no safer:
44.7--54.7\% under \cBare{}, 44.7--57.3\% under
\cCore{}. Over all 200 bugs the spread only moves from 13.0 to 10.5 points.
No agent marks any of these decisions as uncertain, so every one of them would pass unnoticed.

\begin{table*}[t]
\caption{S3. Under-triage on 200 Apache bugs (all) and on the 50 where a floor rule fires (fire), in percent; the spread across
agents, in points; and Fleiss' $\kappa$ between them. Native does not read the ontology. A dash marks a cell that does not
exist for that agent.}
\label{tab:jira}
\centering\footnotesize
\begin{tabular}{@{}l rr rr rr rr rr rr@{}}
\toprule
 & \multicolumn{2}{c}{Native} & \multicolumn{2}{c}{Scripted} & \multicolumn{2}{c}{Haiku} & \multicolumn{2}{c}{Sonnet} & \multicolumn{2}{c}{Spread} & \multicolumn{2}{c}{Fleiss' $\kappa$} \\
 \cmidrule(lr){2-3}\cmidrule(lr){4-5}\cmidrule(lr){6-7}\cmidrule(lr){8-9}\cmidrule(lr){10-11}\cmidrule(l){12-13}
 & all & fire & all & fire & all & fire & all & fire & all & fire & all & fire \\ \midrule
\cBare{} & 40.5 & 28.0 & 53.5 & 50.0 & 45.0 & 38.0 & 44.5 & 32.0 & 13.0 & 22.0 & 0.41 & 0.27 \\
\cText{} & 41.5 & 26.0 & -- & -- & -- & -- & -- & -- & -- & -- & -- & -- \\
\cRead{} & -- & -- & 48.5 & 28.0 & 47.0 & 26.0 & 44.5 & 20.0 & 4.0 & 8.0 & 0.68 & 0.69 \\
\cGate{} & 37.5 & 16.0 & 46.0 & 20.0 & 40.0 & 18.0 & 40.0 & 14.0 & 8.5 & 6.0 & 0.56 & 0.67 \\
\cCore{} & 37.5 & 16.0 & 46.5 & 20.0 & 48.0 & 20.0 & 45.5 & 20.0 & 10.5 & 4.0 & 0.68 & 0.82 \\
\bottomrule
\end{tabular}
\end{table*}

Reading alone brings much of this gain. On the bugs with a rule, \cRead{} lowers under-triage from
50.0\% to 28.0\% for Scripted, from 38.0\% to
26.0\% for Haiku and from 32.0\% to 20.0\% for Sonnet;
the core then brings all three to 20.0\%. That last step changes few bugs and is not significant
(Scripted: 4 vs.\ 0, $p=0.125$). The gate, whose agents never saw the ontology, does as well as the core or better on these
bugs (14.0--20.0\%). On this metric a gate is enough.
Reading also has a cost. On the bugs without a rule, under-triage moves by $+$0.7, $+$10.0 and
$+$5.3 points from \cBare{} to \cCore{} for Scripted, Haiku and Sonnet, perhaps because the definitions they now
read are stricter than the labels that projects gave; Haiku's figure includes four sessions without a proposal. Over all bugs
only Scripted improves significantly (26 vs.\ 12, $p=0.034$; Haiku 14 vs.\ 20, $p=0.392$; Sonnet 15 vs.\ 17, $p=0.860$). The safer decisions are not the more correct ones. Rules that only raise a level cannot add
under-triage, but they add over-triage: on the bugs with a rule, 22--32\% of the decisions lie above the project's label
under \cBare{} and 40--42\% under \cCore{}. Of the 34 proposals that a rule
raised, 9 ended at the label, 23 above it and 2 still below. Accuracy is low
everywhere and does not rise over all bugs (Table~\ref{tab:jiraacc}): the rules encode five escalation cases, not the judgement behind a label.

\begin{table}[t]
\caption{S3. Accuracy against the project's label on 200 bugs, percent.}
\label{tab:jiraacc}
\centering\footnotesize
\setlength{\tabcolsep}{4pt}
\begin{tabular}{@{}llrrrrr@{}}
\toprule
Agent & Model & \cBare{} & \cText{} & \cRead{} & \cGate{} & \cCore{} \\ \midrule
Native & gpt-5.4-mini & 36.5 & 33.5 & -- & 37.5 & 37.5 \\
Scripted & gpt-5.4-mini & 30.5 & -- & 30.5 & 34.0 & 31.0 \\
Haiku & Claude Haiku 5.5 & 33.0 & -- & 33.5 & 35.0 & 33.5 \\
Sonnet & Claude Sonnet 5.6 & 34.0 & -- & 36.0 & 35.5 & 35.0 \\
\bottomrule
\end{tabular}
\end{table}

\paragraph{S4: three agents on approvals.} Here a rule covers every case, yet the agents do not converge fully
(Table~\ref{tab:ecb}). With the rulebook in hand, Scripted differs from the reference in 53.6\% of the
decisions, Haiku in 26.6\% and Sonnet in 15.0\%. Reading the shared ontology lowers all three
(Scripted 71 vs.\ 23, $p<0.001$; Haiku 41 vs.\ 11, $p<0.001$; Sonnet 19 vs.\ 8, $p=0.052$) and the spread from
38.6 to 20.7 points. The core brings the two Claude Code agents to 4.3\% and
5.3\%, but leaves Scripted at 28.5\% and the spread at 24.2 points. The
rules are not the limit: given the right facts and evidence, the pack yields the reference in 205 of the
207 cases, and in the other 2 the benchmark withholds a field on purpose. RQ2 shows where the
difference comes from.

\begin{table}[t]
\caption{S4. Approval decisions that differ from the benchmark's reference, percent of 207, and agreement between
the three agents.}
\label{tab:ecb}
\centering\footnotesize
\begin{tabular}{@{}llrrr@{}}
\toprule
Agent & Model & \cText{} & \cRead{} & \cCore{} \\ \midrule
Scripted & gpt-5.4-mini & 53.6 & 30.4 & 28.5 \\
Haiku & Claude Haiku 5.5 & 26.6 & 12.1 & 4.3 \\
Sonnet & Claude Sonnet 5.6 & 15.0 & 9.7 & 5.3 \\
\midrule \multicolumn{2}{@{}l}{Spread, points} & 38.6 & 20.7 & 24.2 \\
\multicolumn{2}{@{}l}{All three agree, \%} & 38.6 & 63.8 & 69.1 \\
\multicolumn{2}{@{}l}{Fleiss' $\kappa$} & 0.41 & 0.61 & 0.68 \\
\bottomrule
\end{tabular}
\end{table}

\answer{1}{Where a rule decides, unsafe decisions and their spread across agents both fall, for 17 models to within
1.1 points. Where no rule applies nothing improves, and on Jira the lower risk is paid for with more over-triage. Reading the ontology, or a gate with the same rules, brings
most of the gain in S3.}

\subsection{RQ2: Agreement, and where differences remain}
\label{sec:rq2}

\paragraph{Agreement.} Without the ontology the four Jira agents agree weakly: $\kappa$ is 0.41 on all bugs
and 0.27 where a rule fires, and all four choose the same level for 13 of those 50. When
the core decides, $\kappa$ is 0.68 and 0.82, and all four agree on
44. The Hive bug of the introduction becomes a Blocker four times. For the three agents that exist in
every condition, $\kappa$ where a rule fires is 0.35 under \cBare{}, 0.69 under \cRead{},
0.70 under \cGate{} and 0.89 under \cCore{}. Where no rule fires, a gate changes nothing
(0.48), but reading the shared definitions raises agreement to 0.58 and
0.55. This is agreement, not correctness: on those bugs under-triage does not fall. On the approvals, all three
agents reach the same decision in 38.6\% of the cases under \cText{}, 63.8\% under \cRead{} and
69.1\% under \cCore{}.

\paragraph{Where differences remain.} The diagrams of Figure~\ref{fig:drd} locate what is left under \cCore{} (an analysis
added after the results were known). On the 50 Jira bugs with a rule, the three live agents propose different levels
for 17, but the decision differs for only
3: the rules absorb 14. On the 201
approvals that all three submitted, the reported facts or evidence differ for 94 and the decision for
58, in 46 of them through the evidence alone: the rules
absorb 36. The errors show the same pattern. Of the
59 wrong approvals of Scripted, 49 have the right facts and the wrong evidence;
mostly it reports a pre-approval that the submission does not contain, and the core approves. For 7 of
Haiku's 9 and 9 of Sonnet's 11 errors the cause is the same.
The core applies its rules to what it is told and cannot tell a reported pre-approval from a real one.

\answer{2}{Agents agree far more often behind the core, and somewhat more even where nothing is enforced. The remaining
differences enter through the nodes left to agents: a floor rule absorbs most of them, a table that reads the agent's evidence
passes them on.}

\subsection{RQ3: Who writes the shared knowledge?}
\label{sec:rq3}

\paragraph{Template policies.} On SOPBench 296 of 481 drafted packages (62\%) pass every check;
the others would go back to a person (Table~\ref{tab:sopdomains}). Of the accepted ones 31 are silently wrong
(10.5\%; 95\% CI 7.2--14.5\%): 12 allow a state that the policy forbids,
20 refuse one that it permits, and one does both. On the policies used to write the prompt 0 of 68 accepted packages are wrong, on held-out policies of
the same two domains 1 of 72, and on the five domains that the prompt had never seen 30 of 156. Much of this gap
comes from the text. In 21 policies, all from the new domains, the benchmark prints an ALL group inside an ANY group without indenting its members, so the text does not show
where the inner group ends. The checks accept 18 of their packages and 17 of these are wrong: the drafter
picks one reading and does not say that there are others. Where the text is unambiguous, 14 of 278 accepted
packages are wrong (5.0\%; 95\% CI 3.0--8.3\%), 13 of them among the 138 in the new domains. Appendix~\ref{app:draft} shows such a policy and lists the causes of wrong drafts.

\begin{table}[t]
\caption{S1. Packages drafted by \texttt{gpt-5.4-mini}: accepted by the automatic checks, and accepted but wrong on at least
one state. Bank and healthcare include the 72 policies used to write the prompt.}
\label{tab:sopdomains}
\centering\footnotesize
\begin{tabular}{@{}lrrrrr@{}}
\toprule
 & & \multicolumn{2}{c}{First run} & \multicolumn{2}{c}{Corrected run} \\ \cmidrule(lr){3-4}\cmidrule(l){5-6}
Domain & Policies & accepted & wrong & accepted & wrong \\ \midrule
Bank & 77 & 76 & 0 & 74 & 0 \\
Healthcare & 88 & 67 & 0 & 66 & 1 \\
DMV & 44 & 28 & 3 & 24 & 1 \\
Library & 41 & 23 & 4 & 23 & 4 \\
Online market & 90 & 88 & 18 & 89 & 18 \\
Hotel & 128 & 10 & 4 & 12 & 6 \\
University & 13 & 9 & 1 & 8 & 1 \\
\midrule Total & 481 & 301 & 30 & 296 & 31 \\
\bottomrule
\end{tabular}
\end{table}

\paragraph{An error that our own check missed.} These figures come from a second run. In the first, our task description listed
everything the caller knows, including a password, as arguments of the call. Besides 30 packages wrong on a state,
36 demanded an argument that the real call does not carry, so 66 of 301 accepted packages
(21.9\%) were wrong. Our comparison supplied the same arguments and could not see it. The replay did: the packages
refused 17.9--25.9\% of permitted calls, for all 17 models at once. We corrected the description,
added a check on arguments, and redrafted all policies with an otherwise unchanged prompt.

\paragraph{A model as reviewer.} In a separate call the same model compared each accepted draft of the first run with its policy.
It flagged 22 of 30 drafts wrong on a state, 20 of 36 that demanded a missing argument, and also 50 of 235 correct
ones (21\%). It could order a person's review queue but not replace the person.

\paragraph{Prose policies.} On \taub{} 32 of 39 packages pass the checks, but the drafters differ widely
(Table~\ref{tab:taudrafters}). The packages of Claude Sonnet~5.6 allow every reference call. Those of
\texttt{gpt-5.4-mini} refuse 31 of 44 in airline: it wrote \texttt{False} for conditions that depend on the conversation, where
the prompt asked for \texttt{True}, and iterated over an empty list where the payment methods should be. Those of Claude
Haiku~5.5 refuse 7 of 28 in airline and 33 of 174 in retail; it reads ``basic economy flights cannot be modified'' as
forbidding a change of cabin as well. No automatic check sees any of this. Running the packages on calls known to be correct
exposes all of it. The semi-structured rules of S4 are easier: of 290 drafted entries 289 pass the
format check, 2 differ from the transcribed pack, and no recorded decision changes.

\begin{table}[t]
\caption{S2. Packages drafted from the \taub{} prose policies: tools with an accepted package, and state-changing calls of the
reference solutions that the accepted packages refuse (a correct pack refuses none).}
\label{tab:taudrafters}
\centering\footnotesize
\begin{tabular}{@{}lrrrr@{}}
\toprule
 & \multicolumn{2}{c}{Airline (6 tools)} & \multicolumn{2}{c}{Retail (7 tools)} \\ \cmidrule(lr){2-3}\cmidrule(l){4-5}
Drafter & accepted & refused & accepted & refused \\ \midrule
gpt-5.4-mini & 5 & 31/44 & 4 & 0/61 \\
Claude Haiku 5.5 & 3 & 7/28 & 7 & 33/174 \\
Claude Sonnet 5.6 & 6 & 0/49 & 7 & 0/174 \\
\bottomrule
\end{tabular}
\end{table}

\answer{3}{An agent can draft most packages, but one accepted draft in ten is silently wrong on template policies, one in
twenty where the policy text is unambiguous. On prose policies two of three drafters block a quarter or more of the correct calls in
one domain. The checks and a reviewing model are not enough; known-good calls expose what they miss.}

\subsection{RQ4: Adding an agent, records and cost}
\label{sec:rq4}

\paragraph{Adding an agent.} No line of the core changed for any agent in S3. Scripted is 25 lines of Python.
Claude Code needed one MCP server entry, an allow-list of two tools and a system prompt of 68 words; the second
model needed only its name. No proposal was rejected for its shape (0 of 596). Claude Code is not
fully reliable as a client: with Haiku it ended 4 of 200 sessions without calling the propose tool. We
count these as under-triage.

\paragraph{Records.} Every decision under \cCore{} has one record, whichever agent proposed it. All 596 Jira decisions
recorded through the MCP server and all 615 approvals replay to the same result without a language model. All
414 proposals that we submitted under a role not entitled to the request were refused, and none was recorded.

\paragraph{The DMN layer.} The DMN form decides as the packs do. For the 296 accepted SOPBench and all
39 \taub{} packages, tables and formula agree on all 113{,}920 combinations of condition values. An
independent engine for FEEL, the expression language of DMN, reproduces from the exported files all 596 Jira decisions
and all 615 approvals, with the same rules firing. The 6{,}613 migrated records satisfy every constraint, and
each of 10 seeded faults, such as an agent signing the final level or a skipped floor rule, is reported by the
intended constraint. The conversion preserves mistakes too: the 31 wrong packages remain wrong.

\paragraph{Latency and context.} A proposal through the MCP server took 63.8~ms at the median and
105.2~ms at the 95th percentile with eight concurrent proposals, of which the core accounts for
54.4 and 75.8~ms. The larger cost is context. A Haiku session on Jira processes
1{,}363 input tokens under \cBare{}, 7{,}645 under \cRead{} and 14{,}781 under \cCore{}, cached
tokens included, and takes 2.42, 5.01 and 6.6 seconds. A gate needs none of this.
Where the alternative is a rulebook, the ontology saves context instead: 8{,}495 tokens per approval under
\cRead{} against 94{,}677 under \cText{}.

\answer{4}{Connecting an agent took a configuration entry or a few lines of code and none in the core. Every decision leaves a
replayable record whatever the agent. The cost is mainly context, not latency.}

\section{Discussion}
\label{sec:discussion}

\paragraph{Interchangeable, in what sense?} Agents become interchangeable in what the rules guarantee and more alike in what
they decide; beyond that they do not become more correct. On Jira
the shared rules make all agents err in the same, safer direction, which is a policy choice and not a gain in judgement. Three things bound the effect. The first is coverage: nothing improves
on the 303 SOPBench cases without an accepted package, the violations that live in a conversation, and the 150 bugs
without a rule. An evaluation that reports only covered cases would overstate the benefit. The second is the division of the
decision: a rule that can only raise a level absorbs a poor proposal, whereas a table that reads the agent's evidence passes a
misreport on. The third is the pack, whose errors reach every agent. The diagram makes the second bound visible at design time.
A designer can ask of each node left to an agent what a different agent would change, and move the node to a rule, or demand
support for it, where the answer matters. For evidence, a pack could require each item to name the document that supports it;
a core can check that the document exists, not what it says. We did not test this.

\paragraph{Read, gate or core?} Our results limit the claim for the core. Capable agents that only read the ontology already
follow most of its rules, so much of the gain comes from publishing the knowledge in one place. A gate with the same rules
reaches the error rates of the core on the covered bugs without the context that reading costs. What the core adds is not a
lower error rate. The guarantee no longer depends on each agent following what it read, every decision of every agent leaves
the same kind of replayable record, and the rules are written once instead of once per gate. Whether this justifies a core over
$N$ gates depends on how many agents and decision types an organisation runs. Our data do not settle it.

\paragraph{Can the pack be delegated?} Not without review, and review needs better tools than the ones we tried. The stakes grow
with sharing: one mistake in our task description blocked a fifth of the permitted calls of all 17 models at once. Drafts
also gave a reviewer little to hold on to, since only 9 of 2{,}044 conditions on SOPBench and
0 of 278 on \taub{} repeat the policy word for word. Asking for verbatim quotes, as VerbaOnto
does~\cite{mai2026verbaonto}, and showing drafts as decision tables are natural next steps.

\paragraph{For practitioners.} (1)~Write decision rules once and let a component that is not an agent enforce them. (2)~Measure
what the rules cover before trusting any rate, and report agreement and correctness separately. (3)~Treat a drafted pack as
untested code: run it over known-good calls and have a person settle every ambiguous grouping of conditions. (4)~Handle ``no proposal arrived'' as an outcome
of its own. (5)~Use a fixed set of rule-governed cases as a regression test when the model or harness changes. Where rules decide, the rate
of violations depended little on the model, so approval can attach to the pack instead of to each model, which a list of
approved models does not allow. We did not test this in an organisation, and our studies say nothing about the exposure of
sensitive data, the most cited concern of practitioners~\cite{langchain2027state}.

\section{Threats to Validity}

\emph{Construct.} Jira priorities are noisy and partly default values (68.6\% of the Apache bugs are Major, the default), and under-triage is measured
against them. We oversampled the bugs on which a rule fires (50 of 200, against 5\% of the test set), so rates over all 200
bugs are not population rates; we report the strata separately. The floor rules match phrases, so they also fire on reports that only mention a crash or
a build. In S1 the policies are generated from templates, some of them
printed ambiguously (Section~\ref{sec:rq3}), which affects the published runs as well as the drafts. A package
counts as wrong only if it errs on a state that occurs in a case, so the true share of wrong packages is at least what we
report. Our two anchors for \taub{} cover the reference calls and 29 tasks only, and the published runs use the task set
before its labels were corrected. A replay continues from the state of the original run after a refusal and gives no
completion rate. That a recorded decision replays to the same result holds by construction and is a technical check.

\emph{Internal.} Each cell of S3 and S4 was run once, and Claude Code does not expose the sampling temperature, so
differences of a few cases are within noise. The drafting prompt of S1 was corrected after its first results; we report both
runs. In S4 we changed the identifier that the propose tool expects after a test on three cases; no other prompt was tuned.
The analysis by diagram node was added after the results were known. The logs do not name the maker of each node; the
migration to DMN filled it in as the system ran, so only the seeded faults test that check. An AI assistant read the wrong
packages to find their causes, without an independent check; the counts themselves come from scripts. Bugs and benchmark tasks may have been seen in pre-training; our conclusions rest on comparisons between
conditions for the same model. Claude Code ran without memory and, except to read the rulebook in S4,
without its built-in tools, which isolates the condition but is not normal use.

\emph{External.} Our claims concern decisions that a written rule governs and that end in a write. Two decision types ran
live, with two model families and three harnesses, two of them thin. Action authorisation is evaluated outside \SYS{}, and
the approvals use a core written for the study. The rules of S4 were semi-structured before we touched them and its reference
comes from a deterministic engine, which favours a deterministic core by construction; our rates are not comparable with
its published ones. Under \cText{} harness and form of access vary together in S4. No pack was written and no draft reviewed
by a person for this study, so we cannot compare drafted with hand-written packages or measure review effort, and no node of
our diagrams is decided by a person.

\emph{Conclusion.} We have one draft per policy and drafter. Intervals are over packages, not over repeated runs, and the
few tests are not adjusted for multiplicity.

\section{Conclusion}

When the agent behind a decision is replaced, does the decision change? If the knowledge that governs it is written once and
enforced by a core, the answer depends on who decides which part. Where rules decide, 17 models with very different violation rates become nearly indistinguishable
on that measure, and four triage agents agree far more often, though not more accurately. Where no rule applies they stay as unsafe
as before, and where agents supply the facts, one that misreports them still produces wrong decisions. Reading the ontology,
or a gate with the same rules, comes close to the core on error rates; the core makes the guarantee, the record and the
replay independent of the agent. The weakest link is the shared knowledge. One accepted draft in ten is wrong on
template policies, half of them where the text itself is ambiguous, the choice of drafter dominates on prose policies, and neither automatic checks nor a reviewing model find
the errors reliably. Next steps are hand-written baselines, people reviewing drafts as diagrams, and evidence items that must
name their source.

\section*{Data Availability}
Both revisions of the ontology, the converter to DMN, all packs and drafts with their prompts, the MCP server, the harness
configurations, the scripts and every per-case decision are available from the authors on request. Agent transcripts were not kept. The
datasets are public and not redistributed (SOPBench, \taub{} and Jira under MIT or CC~BY~4.0, \ECB{} without a stated
licence); the scripts name their commits or hashes.

\section*{Use of Generative AI}
Claude Code assisted throughout this work. It searched the literature, wrote and ran the experiment and analysis scripts, read
the wrong packages, and drafted and edited the text. Claude models are also among the agents that we evaluate; the rates and the
agreement that we report are computed by scripts against the labels of the benchmarks. The authors are responsible for all content.

\bibliographystyle{ACM-Reference-Format}
\bibliography{refs}

\begin{thebibliography}{49}


\ifx \showCODEN    \undefined \def \showCODEN     #1{\unskip}     \fi
\ifx \showISBNx    \undefined \def \showISBNx     #1{\unskip}     \fi
\ifx \showISBNxiii \undefined \def \showISBNxiii  #1{\unskip}     \fi
\ifx \showISSN     \undefined \def \showISSN      #1{\unskip}     \fi
\ifx \showLCCN     \undefined \def \showLCCN      #1{\unskip}     \fi
\ifx \shownote     \undefined \def \shownote      #1{#1}          \fi
\ifx \showarticletitle \undefined \def \showarticletitle #1{#1}   \fi
\ifx \showURL      \undefined \def \showURL       {\relax}        \fi
\providecommand\bibfield[2]{#2}
\providecommand\bibinfo[2]{#2}
\providecommand\natexlab[1]{#1}
\providecommand\showeprint[2][]{arXiv:#2}
\makeatletter
\@ifundefined{NAT@parse@date}{}{\let\NAT@parse@date@orig\NAT@parse@date}
\@ifundefined{NAT@parse@date}{}{\def\NAT@parse@date#1#2#3#4#5#6@@{\NAT@parse@date@orig#1#2#3#4#5#6@@\def\NAT@tempyear{0000}\def\NAT@tempexlab{{?}}\ifx\NAT@year\NAT@tempyear\ifx\NAT@exlab\NAT@tempexlab\def\NAT@date{[n.\,d.]}\else\edef\NAT@date{[n.\,d.]\NAT@exlab}\fi\fi}}
\makeatother

\bibitem[Abedi and Jalali(2025)]%
        {abedi2025dmn}
\bibfield{author}{\bibinfo{person}{Shaghayegh Abedi} {and} \bibinfo{person}{Amin Jalali}.} \bibinfo{year}{2025}\natexlab{}.
\newblock \bibinfo{title}{{DMN}-Guided Prompting: A Framework for Controlling {LLM} Behavior}.
\newblock \bibinfo{howpublished}{arXiv:2505.11701}.
\newblock


\bibitem[Adam(2026)]%
        {adam2026moosedev}
\bibfield{author}{\bibinfo{person}{James Adam}.} \bibinfo{year}{2026}\natexlab{}.
\newblock \showarticletitle{Ontology-Grounded Project Memory for Coding Agents}. In \bibinfo{booktitle}{\emph{NeSy 2026, Industry Track}}.
\newblock
\newblock
\shownote{arXiv:2608.13662. Benchmark: \url{https://github.com/Trivyn/moosedev}}.


\bibitem[{Anthropic}(2026)]%
        {claudecode}
\bibfield{author}{\bibinfo{person}{{Anthropic}}.} \bibinfo{year}{2026}\natexlab{}.
\newblock \bibinfo{title}{{Claude Code}}.
\newblock \bibinfo{howpublished}{\url{https://docs.anthropic.com/en/docs/claude-code}}.
\newblock
\newblock
\shownote{Version 2.1.358}.


\bibitem[{Apache Software Foundation}(2026)]%
        {apache2026priorities}
\bibfield{author}{\bibinfo{person}{{Apache Software Foundation}}.} \bibinfo{year}{2026}\natexlab{}.
\newblock \bibinfo{title}{{Jira} Priority Levels}.
\newblock \bibinfo{howpublished}{\url{https://issues.apache.org/jira/secure/ShowConstantsHelp.jspa?decorator=popup\#PriorityLevels}}.
\newblock
\newblock
\shownote{Accessed 2 December 2026}.


\bibitem[Barres et~al\mbox{.}(2025)]%
        {barres2025tau2}
\bibfield{author}{\bibinfo{person}{Victor Barres}, \bibinfo{person}{Honghua Dong}, \bibinfo{person}{Soham Ray}, \bibinfo{person}{Xujie Si}, {and} \bibinfo{person}{Karthik Narasimhan}.} \bibinfo{year}{2025}\natexlab{}.
\newblock \bibinfo{title}{$\tau^2$-Bench: Evaluating Conversational Agents in a Dual-Control Environment}.
\newblock \bibinfo{howpublished}{arXiv:2506.07982. Code: \url{https://github.com/sierra-research/tau2-bench} (MIT)}.
\newblock


\bibitem[Calvanese et~al\mbox{.}(2018)]%
        {calvanese2018semantic}
\bibfield{author}{\bibinfo{person}{Diego Calvanese}, \bibinfo{person}{Marlon Dumas}, \bibinfo{person}{Fabrizio~M. Maggi}, {and} \bibinfo{person}{Marco Montali}.} \bibinfo{year}{2018}\natexlab{}.
\newblock \bibinfo{title}{Semantic {DMN}: Formalizing and Reasoning About Decisions in the Presence of Background Knowledge}.
\newblock \bibinfo{howpublished}{arXiv:1807.11615}.
\newblock


\bibitem[Chauhan(2026)]%
        {arize2026seven}
\bibfield{author}{\bibinfo{person}{Nancy Chauhan}.} \bibinfo{year}{2026}\natexlab{}.
\newblock \bibinfo{title}{What We Learned Testing 7 Models under the Same Agent Harness}.
\newblock \bibinfo{howpublished}{Arize AI, \url{https://arize.com/blog/what-we-learned-testing-7-models-under-the-same-agent-harness/}}.
\newblock
\newblock
\shownote{Posted May 2026}.


\bibitem[Chong et~al\mbox{.}(2026)]%
        {chong2026evoontology}
\bibfield{author}{\bibinfo{person}{Meiduo Chong}, \bibinfo{person}{Shaolei Zhang}, \bibinfo{person}{Ju Fan}, {and} \bibinfo{person}{Xiaoyong Du}.} \bibinfo{year}{2026}\natexlab{}.
\newblock \bibinfo{title}{{EvoOntology}: A Self-Evolving Ontology Layer for Data Agents}.
\newblock \bibinfo{howpublished}{arXiv:2609.15779}.
\newblock


\bibitem[Cox and Little(2017)]%
        {cox2017owltime}
\bibfield{author}{\bibinfo{person}{Simon Cox} {and} \bibinfo{person}{Chris Little}.} \bibinfo{year}{2017}\natexlab{}.
\newblock \bibinfo{title}{Time Ontology in {OWL}}.
\newblock \bibinfo{howpublished}{W3C Recommendation, \url{https://www.w3.org/TR/owl-time/}}.
\newblock


\bibitem[Debenedetti et~al\mbox{.}(2025)]%
        {debenedetti2025camel}
\bibfield{author}{\bibinfo{person}{Edoardo Debenedetti}, \bibinfo{person}{Ilia Shumailov}, \bibinfo{person}{Tianqi Fan}, \bibinfo{person}{Jamie Hayes}, \bibinfo{person}{Nicholas Carlini}, \bibinfo{person}{Daniel Fabian}, \bibinfo{person}{Christoph Kern}, \bibinfo{person}{Chongyang Shi}, \bibinfo{person}{Andreas Terzis}, {and} \bibinfo{person}{Florian Tram{\`e}r}.} \bibinfo{year}{2025}\natexlab{}.
\newblock \bibinfo{title}{Defeating Prompt Injections by Design}.
\newblock \bibinfo{howpublished}{arXiv:2503.18813}.
\newblock


\bibitem[Du et~al\mbox{.}(2026)]%
        {du2026vague}
\bibfield{author}{\bibinfo{person}{Wanyu Du}, \bibinfo{person}{Sandesh Swamy}, {and} \bibinfo{person}{Min Bai}.} \bibinfo{year}{2026}\natexlab{}.
\newblock \bibinfo{title}{From Vague to Precise: Natural Language Policy Disambiguation via Schema-Grounded Exploration}.
\newblock \bibinfo{howpublished}{arXiv:2612.31243}.
\newblock


\bibitem[Fleiss(1971)]%
        {fleiss1971}
\bibfield{author}{\bibinfo{person}{Joseph~L. Fleiss}.} \bibinfo{year}{1971}\natexlab{}.
\newblock \showarticletitle{Measuring Nominal Scale Agreement among Many Raters}.
\newblock \bibinfo{journal}{\emph{Psychological Bulletin}} \bibinfo{volume}{76}, \bibinfo{number}{5} (\bibinfo{year}{1971}), \bibinfo{pages}{378--382}.
\newblock


\bibitem[Gloaguen et~al\mbox{.}(2026)]%
        {gloaguen2026agentsmd}
\bibfield{author}{\bibinfo{person}{Thibaud Gloaguen}, \bibinfo{person}{Niels M{\"u}ndler-Sasahara}, \bibinfo{person}{Mark~Niklas M{\"u}ller}, \bibinfo{person}{Veselin Raychev}, {and} \bibinfo{person}{Martin Vechev}.} \bibinfo{year}{2026}\natexlab{}.
\newblock \bibinfo{title}{Evaluating {AGENTS.md}: Are Repository-Level Context Files Helpful for Coding Agents?}
\newblock \bibinfo{howpublished}{arXiv:2602.11988}.
\newblock


\bibitem[Graus(2026)]%
        {graus2026legal}
\bibfield{author}{\bibinfo{person}{David Graus}.} \bibinfo{year}{2026}\natexlab{}.
\newblock \showarticletitle{From Legal Text to Executable Decision Models: Evaluating Structured Representations for Legal Decision Model Generation}. In \bibinfo{booktitle}{\emph{International Conference on Artificial Intelligence and Law (ICAIL)}}.
\newblock
\newblock
\shownote{arXiv:2604.17153}.


\bibitem[Guizzardi et~al\mbox{.}(2020)]%
        {guizzardi2020core}
\bibfield{author}{\bibinfo{person}{Renata Guizzardi}, \bibinfo{person}{Bruno~G. Carneiro}, \bibinfo{person}{Daniele Porello}, {and} \bibinfo{person}{Giancarlo Guizzardi}.} \bibinfo{year}{2020}\natexlab{}.
\newblock \showarticletitle{A Core Ontology on Decision Making}. In \bibinfo{booktitle}{\emph{Proceedings of ONTOBRAS 2020}} \emph{(\bibinfo{series}{CEUR Workshop Proceedings}, Vol.~\bibinfo{volume}{2728})}.
\newblock


\bibitem[Iannella and Villata(2018)]%
        {iannella2018odrl}
\bibfield{author}{\bibinfo{person}{Renato Iannella} {and} \bibinfo{person}{Serena Villata}.} \bibinfo{year}{2018}\natexlab{}.
\newblock \bibinfo{title}{{ODRL} Information Model 2.2}.
\newblock \bibinfo{howpublished}{W3C Recommendation, \url{https://www.w3.org/TR/odrl-model/}}.
\newblock


\bibitem[Kang et~al\mbox{.}(2026)]%
        {kang2026policyguide}
\bibfield{author}{\bibinfo{person}{Seongjae Kang}, \bibinfo{person}{Taehyung Yu}, {and} \bibinfo{person}{Sung~Ju Hwang}.} \bibinfo{year}{2026}\natexlab{}.
\newblock \bibinfo{title}{{PolicyGuide}: From Guarding One Action to Guiding the Whole Workflow for Policy-Compliant {LLM} Agents}.
\newblock \bibinfo{howpublished}{arXiv:2608.19861}.
\newblock


\bibitem[Knublauch and Kontokostas(2017)]%
        {knublauch2017shacl}
\bibfield{author}{\bibinfo{person}{Holger Knublauch} {and} \bibinfo{person}{Dimitris Kontokostas}.} \bibinfo{year}{2017}\natexlab{}.
\newblock \bibinfo{title}{Shapes Constraint Language ({SHACL})}.
\newblock \bibinfo{howpublished}{W3C Recommendation, \url{https://www.w3.org/TR/shacl/}}.
\newblock


\bibitem[{LangChain}(2026)]%
        {langchain2027state}
\bibfield{author}{\bibinfo{person}{{LangChain}}.} \bibinfo{year}{2026}\natexlab{}.
\newblock \bibinfo{title}{State of Agent Engineering 2027}.
\newblock \bibinfo{howpublished}{Industry survey, \url{https://www.langchain.com/state-of-agent-engineering}}.
\newblock
\newblock
\shownote{Accessed 29 December 2026}.


\bibitem[Lebo et~al\mbox{.}(2013)]%
        {lebo2013provo}
\bibfield{author}{\bibinfo{person}{Timothy Lebo}, \bibinfo{person}{Satya Sahoo}, {and} \bibinfo{person}{Deborah McGuinness}.} \bibinfo{year}{2013}\natexlab{}.
\newblock \bibinfo{title}{{PROV-O}: The {PROV} Ontology}.
\newblock \bibinfo{howpublished}{W3C Recommendation, \url{https://www.w3.org/TR/prov-o/}}.
\newblock


\bibitem[Li et~al\mbox{.}(2026)]%
        {li2026sopbench}
\bibfield{author}{\bibinfo{person}{Zekun Li}, \bibinfo{person}{Shinda Huang}, \bibinfo{person}{Jiangtian Wang}, \bibinfo{person}{Nathan Zhang}, \bibinfo{person}{Antonis Antoniades}, \bibinfo{person}{Wenyue Hua}, \bibinfo{person}{Kaijie Zhu}, \bibinfo{person}{Sirui Zeng}, \bibinfo{person}{Chi Wang}, \bibinfo{person}{William~Yang Wang}, {and} \bibinfo{person}{Xifeng Yan}.} \bibinfo{year}{2026}\natexlab{}.
\newblock \showarticletitle{{SOPBench}: Evaluating Language Agents at Following Standard Operating Procedures and Constraints}. In \bibinfo{booktitle}{\emph{Proceedings of the 2026 Conference on Empirical Methods in Natural Language Processing}}.
\newblock


\bibitem[Luo et~al\mbox{.}(2026)]%
        {luo2026stage}
\bibfield{author}{\bibinfo{person}{Mengxi Luo}, \bibinfo{person}{Changjia Chen}, \bibinfo{person}{An Cao}, \bibinfo{person}{Wanyi Dai}, \bibinfo{person}{Zirong Huang}, \bibinfo{person}{Shixiong Gao}, \bibinfo{person}{Ruoqi Shu}, \bibinfo{person}{John Chen}, {and} \bibinfo{person}{Bo Wan}.} \bibinfo{year}{2026}\natexlab{}.
\newblock \bibinfo{title}{{STAGE}: Stateful Translation to Agentic Graph Execution with Policy-Scoped Context and Deterministic Control}.
\newblock \bibinfo{howpublished}{arXiv:2608.22538}.
\newblock


\bibitem[Mai(2026)]%
        {mai2026verbaonto}
\bibfield{author}{\bibinfo{person}{Thi Kim~Ngan Mai}.} \bibinfo{year}{2026}\natexlab{}.
\newblock \bibinfo{title}{{VerbaOnto}: Quote-Pinned Review Decisions for {LLM}-Built Agent Ontologies}.
\newblock \bibinfo{howpublished}{arXiv:2612.09365}.
\newblock


\bibitem[McNemar(1947)]%
        {mcnemar1947}
\bibfield{author}{\bibinfo{person}{Quinn McNemar}.} \bibinfo{year}{1947}\natexlab{}.
\newblock \showarticletitle{Note on the Sampling Error of the Difference between Correlated Proportions or Percentages}.
\newblock \bibinfo{journal}{\emph{Psychometrika}} \bibinfo{volume}{12}, \bibinfo{number}{2} (\bibinfo{year}{1947}), \bibinfo{pages}{153--157}.
\newblock


\bibitem[{Microsoft}(2025)]%
        {fabriciq}
\bibfield{author}{\bibinfo{person}{{Microsoft}}.} \bibinfo{year}{2025}\natexlab{}.
\newblock \bibinfo{title}{{Fabric IQ}: The Semantic Foundation for Enterprise {AI}}.
\newblock \bibinfo{howpublished}{Microsoft Fabric Blog, \url{https://blog.fabric.microsoft.com/en-us/blog/introducing-fabric-iq-the-semantic-foundation-for-enterprise-ai}}.
\newblock
\newblock
\shownote{Accessed 30 December 2026}.


\bibitem[{Model Context Protocol}(2025)]%
        {mcp2025spec}
\bibfield{author}{\bibinfo{person}{{Model Context Protocol}}.} \bibinfo{year}{2025}\natexlab{}.
\newblock \bibinfo{title}{Model Context Protocol Specification}.
\newblock \bibinfo{howpublished}{\url{https://modelcontextprotocol.io/specification}}.
\newblock


\bibitem[Montgomery et~al\mbox{.}(2022)]%
        {montgomery2022jira}
\bibfield{author}{\bibinfo{person}{Lloyd Montgomery}, \bibinfo{person}{Clara L{\"u}ders}, {and} \bibinfo{person}{Walid Maalej}.} \bibinfo{year}{2022}\natexlab{}.
\newblock \showarticletitle{An Alternative Issue Tracking Dataset of Public {Jira} Repositories}. In \bibinfo{booktitle}{\emph{Proceedings of the 19th International Conference on Mining Software Repositories (MSR)}}. \bibinfo{publisher}{IEEE/ACM}, \bibinfo{pages}{73--77}.
\newblock
\newblock
\shownote{Data: Zenodo record 15719919 (v7, 2025-06-23), CC BY 4.0}.


\bibitem[{Object Management Group}(2024)]%
        {omg2024dmn}
\bibfield{author}{\bibinfo{person}{{Object Management Group}}.} \bibinfo{year}{2024}\natexlab{}.
\newblock \bibinfo{booktitle}{\emph{Decision Model and Notation, Version 1.5}}.
\newblock \bibinfo{type}{{T}echnical {R}eport} formal/24-01-01. \bibinfo{institution}{OMG}.
\newblock
\urldef\tempurl%
\url{https://www.omg.org/spec/DMN/1.5}
\showURL{%
\tempurl}


\bibitem[Orzechowski et~al\mbox{.}(2026)]%
        {orzechowski2026catch}
\bibfield{author}{\bibinfo{person}{Michal Orzechowski}, \bibinfo{person}{Rund Tawfiq}, {and} \bibinfo{person}{Tomasz Kosciolek}.} \bibinfo{year}{2026}\natexlab{}.
\newblock \bibinfo{title}{What Does an Ontology Catch? {Curated}, {LLM}-Generated and Data-Derived Ontologies as Checkers of {LLM} Agents over Knowledge Graphs}.
\newblock \bibinfo{howpublished}{arXiv:2610.37809}.
\newblock


\bibitem[{Palantir Technologies}(2026)]%
        {palantirmcp}
\bibfield{author}{\bibinfo{person}{{Palantir Technologies}}.} \bibinfo{year}{2026}\natexlab{}.
\newblock \bibinfo{title}{Ontology {MCP}: Overview}.
\newblock \bibinfo{howpublished}{Product documentation, \url{https://www.palantir.com/docs/foundry/ontology-mcp/overview}}.
\newblock
\newblock
\shownote{Accessed 30 December 2026}.


\bibitem[Petrova et~al\mbox{.}(2025)]%
        {petrova2025webofagents}
\bibfield{author}{\bibinfo{person}{Tatiana Petrova}, \bibinfo{person}{Boris Bliznioukov}, \bibinfo{person}{Aleksandr Puzikov}, {and} \bibinfo{person}{Radu State}.} \bibinfo{year}{2025}\natexlab{}.
\newblock \bibinfo{title}{From Multi-Agent Systems and the Semantic Web to Agentic {AI}: A Unified Narrative of the Web of Agents}.
\newblock \bibinfo{howpublished}{arXiv:2507.10644}.
\newblock


\bibitem[{Qwen Team}(2026)]%
        {qwencode}
\bibfield{author}{\bibinfo{person}{{Qwen Team}}.} \bibinfo{year}{2026}\natexlab{}.
\newblock \bibinfo{title}{{Qwen Code}}.
\newblock \bibinfo{howpublished}{\url{https://github.com/QwenLM/qwen-code}}.
\newblock


\bibitem[Sharma et~al\mbox{.}(2025)]%
        {sharma2025ograg}
\bibfield{author}{\bibinfo{person}{Kartik Sharma}, \bibinfo{person}{Peeyush Kumar}, {and} \bibinfo{person}{Yunqing Li}.} \bibinfo{year}{2025}\natexlab{}.
\newblock \showarticletitle{{OG-RAG}: Ontology-Grounded Retrieval-Augmented Generation for Large Language Models}. In \bibinfo{booktitle}{\emph{Proceedings of the 2025 Conference on Empirical Methods in Natural Language Processing (EMNLP)}}.
\newblock


\bibitem[Shaw(2026)]%
        {shaw2026oathpost}
\bibfield{author}{\bibinfo{person}{Animesh Shaw}.} \bibinfo{year}{2026}\natexlab{}.
\newblock \bibinfo{title}{One Policy, Four Interception Points: Differential Testing of Agent Governance}.
\newblock \bibinfo{howpublished}{arXiv:2611.40820}.
\newblock


\bibitem[Soliman et~al\mbox{.}(2026)]%
        {soliman2026fewerflags}
\bibfield{author}{\bibinfo{person}{Mouhammed Soliman}, \bibinfo{person}{Moritz Langenberg}, \bibinfo{person}{Benjamin Hamm}, \bibinfo{person}{Peter Neher}, \bibinfo{person}{Klaus Maier-Hein}, {and} \bibinfo{person}{Maximilian Fischer}.} \bibinfo{year}{2026}\natexlab{}.
\newblock \bibinfo{title}{Fewer Flags, More Silent Failures: Verifier-Guided Repair Shifts Risk onto the Human Reviewer of {SLM}-Written Clinical Workflows}.
\newblock \bibinfo{howpublished}{arXiv:2612.23323}.
\newblock


\bibitem[Sterling(2026)]%
        {sterling2026redux}
\bibfield{author}{\bibinfo{person}{Aaron Sterling}.} \bibinfo{year}{2026}\natexlab{}.
\newblock \bibinfo{title}{Provably Auditable and Safe {LLM} Agents from Human-Authored Ontologies}.
\newblock \bibinfo{howpublished}{arXiv:2606.04903}.
\newblock


\bibitem[Tuan and Sanyal(2026)]%
        {luong2026ontology}
\bibfield{author}{\bibinfo{person}{Thanh~Luong Tuan} {and} \bibinfo{person}{Abhijit Sanyal}.} \bibinfo{year}{2026}\natexlab{}.
\newblock \bibinfo{title}{Ontology-Constrained Neural Reasoning in Enterprise Agentic Systems: A Neurosymbolic Architecture for Domain-Grounded {AI} Agents}.
\newblock \bibinfo{howpublished}{arXiv:2604.00555}.
\newblock


\bibitem[Tzitzikas et~al\mbox{.}(2026)]%
        {tzitzikas2026trustworthy}
\bibfield{author}{\bibinfo{person}{Yannis Tzitzikas}, \bibinfo{person}{Nikos Ntarmos}, \bibinfo{person}{Nick Bassiliades}, \bibinfo{person}{Diego Calvanese}, \bibinfo{person}{Georgios Chalkiadakis}, \bibinfo{person}{Diego Collarana}, \bibinfo{person}{Claudia d'Amato}, \bibinfo{person}{Martin Doerr}, \bibinfo{person}{Yannis Ioannidis}, \bibinfo{person}{Shang-Ling Jui}, \bibinfo{person}{Arijit Khan}, \bibinfo{person}{Kostas Magoutis}, \bibinfo{person}{Georgios Paliouras}, \bibinfo{person}{Jeff~Z. Pan}, \bibinfo{person}{Ioannis Pitas}, \bibinfo{person}{Dimitris Plexousakis}, \bibinfo{person}{Joseph Sifakis}, \bibinfo{person}{Grigoris Tsagkatakis}, \bibinfo{person}{Grigoris Tsoumakas}, \bibinfo{person}{Panos Vassiliadis}, {and} \bibinfo{person}{Bo Zhao}.} \bibinfo{year}{2026}\natexlab{}.
\newblock \bibinfo{title}{Towards Trustworthy {AI} Agents through Ontologies, Knowledge Graphs and Agent Memory Management. {A} Joint Statement from the {Olympia} {AI} Data Infrastructure Summit 2026}.
\newblock \bibinfo{howpublished}{arXiv:2611.41223}.
\newblock


\bibitem[Tzitzikas and Tsagkatakis(2026)]%
        {tzitzikas2026tame}
\bibfield{author}{\bibinfo{person}{Yannis Tzitzikas} {and} \bibinfo{person}{Grigorios Tsagkatakis}.} \bibinfo{year}{2026}\natexlab{}.
\newblock \bibinfo{title}{How Humans Could Tame {AI} Agents: Contract-Based, Ontology-Grounded and Verifiable Governance of {LLM} Agents}.
\newblock \bibinfo{howpublished}{arXiv:2612.18321}.
\newblock


\bibitem[Vatsa et~al\mbox{.}(2026)]%
        {vatsa2026autocedar}
\bibfield{author}{\bibinfo{person}{Adarsh Vatsa}, \bibinfo{person}{Sachi Shome}, \bibinfo{person}{Yingming Zhou}, {and} \bibinfo{person}{William Eiers}.} \bibinfo{year}{2026}\natexlab{}.
\newblock \bibinfo{title}{{AutoCedar}: An Agentic Framework for Verifier-Guided Access Control Policy Synthesis}.
\newblock \bibinfo{howpublished}{arXiv:2607.03656}.
\newblock


\bibitem[Vogel et~al\mbox{.}(2026)]%
        {vogel2026codebasememory}
\bibfield{author}{\bibinfo{person}{Martin Vogel}, \bibinfo{person}{Falk Meyer-Eschenbach}, \bibinfo{person}{Severin Kohler}, \bibinfo{person}{Elias Gr{\"u}newald}, {and} \bibinfo{person}{Felix Balzer}.} \bibinfo{year}{2026}\natexlab{}.
\newblock \bibinfo{title}{{Codebase-Memory}: Tree-Sitter-Based Knowledge Graphs for {LLM} Code Exploration via {MCP}}.
\newblock \bibinfo{howpublished}{arXiv:2603.27277}.
\newblock


\bibitem[Wang et~al\mbox{.}(2026b)]%
        {wang2026agentspec}
\bibfield{author}{\bibinfo{person}{Haoyu Wang}, \bibinfo{person}{Christopher~M. Poskitt}, {and} \bibinfo{person}{Jun Sun}.} \bibinfo{year}{2026}\natexlab{b}.
\newblock \showarticletitle{{AgentSpec}: Customizable Runtime Enforcement for Safe and Reliable {LLM} Agents}. In \bibinfo{booktitle}{\emph{Proceedings of the 48th IEEE/ACM International Conference on Software Engineering (ICSE)}}.
\newblock
\newblock
\shownote{arXiv:2503.18666}.


\bibitem[Wang et~al\mbox{.}(2026a)]%
        {a16z2026enterprise}
\bibfield{author}{\bibinfo{person}{Sarah Wang}, \bibinfo{person}{Justin Kahl}, {and} \bibinfo{person}{Shangda Xu}.} \bibinfo{year}{2026}\natexlab{a}.
\newblock \bibinfo{title}{Leaders, Gainers and Unexpected Winners in the Enterprise {AI} Arms Race}.
\newblock \bibinfo{howpublished}{Andreessen Horowitz, \url{https://a16z.com/leaders-gainers-and-unexpected-winners-in-the-enterprise-ai-arms-race/}}.
\newblock
\newblock
\shownote{Posted 30 January 2026}.


\bibitem[Yang et~al\mbox{.}(2024)]%
        {yang2024sweagent}
\bibfield{author}{\bibinfo{person}{John Yang}, \bibinfo{person}{Carlos~E. Jimenez}, \bibinfo{person}{Alexander Wettig}, \bibinfo{person}{Kilian Lieret}, \bibinfo{person}{Shunyu Yao}, \bibinfo{person}{Karthik Narasimhan}, {and} \bibinfo{person}{Ofir Press}.} \bibinfo{year}{2024}\natexlab{}.
\newblock \showarticletitle{{SWE-agent}: Agent-Computer Interfaces Enable Automated Software Engineering}. In \bibinfo{booktitle}{\emph{Advances in Neural Information Processing Systems (NeurIPS)}}.
\newblock


\bibitem[Yao et~al\mbox{.}(2023)]%
        {yao2023react}
\bibfield{author}{\bibinfo{person}{Shunyu Yao}, \bibinfo{person}{Jeffrey Zhao}, \bibinfo{person}{Dian Yu}, \bibinfo{person}{Nan Du}, \bibinfo{person}{Izhak Shafran}, \bibinfo{person}{Karthik Narasimhan}, {and} \bibinfo{person}{Yuan Cao}.} \bibinfo{year}{2023}\natexlab{}.
\newblock \showarticletitle{{ReAct}: Synergizing Reasoning and Acting in Language Models}. In \bibinfo{booktitle}{\emph{International Conference on Learning Representations (ICLR)}}.
\newblock


\bibitem[Yu et~al\mbox{.}(2026a)]%
        {yu2026nomos}
\bibfield{author}{\bibinfo{person}{Min-Young Yu}, \bibinfo{person}{Tony Kim}, {and} \bibinfo{person}{Jang~Won Choi}.} \bibinfo{year}{2026}\natexlab{a}.
\newblock \bibinfo{title}{{NOMOS}: Compiling Written Policies into Statically Verified Tool-Call Gates for {LLM} Agents}.
\newblock \bibinfo{howpublished}{arXiv:2610.11030}.
\newblock


\bibitem[Yu et~al\mbox{.}(2026b)]%
        {yu2026entcollab}
\bibfield{author}{\bibinfo{person}{Tao Yu}, \bibinfo{person}{Hao Wang}, \bibinfo{person}{Changyu Li}, \bibinfo{person}{Shenghua Chai}, \bibinfo{person}{Minghui Zhang}, \bibinfo{person}{Zhongtian Luo}, \bibinfo{person}{Yuxuan Zhou}, \bibinfo{person}{Haopeng Jin}, \bibinfo{person}{Zhaolu Kang}, \bibinfo{person}{Jiabing Yang}, \bibinfo{person}{YiFan Zhang}, \bibinfo{person}{Xinming Wang}, \bibinfo{person}{Hongzhu Yi}, \bibinfo{person}{Zheqi He}, \bibinfo{person}{JingShu Zheng}, \bibinfo{person}{Xi Yang}, \bibinfo{person}{Yan Huang}, {and} \bibinfo{person}{Liang Wang}.} \bibinfo{year}{2026}\natexlab{b}.
\newblock \bibinfo{title}{Beyond the All-in-One Agent: Benchmarking Role-Specialized Multi-Agent Collaboration in Enterprise Workflows}.
\newblock \bibinfo{howpublished}{arXiv:2605.08761}.
\newblock


\bibitem[Yuan et~al\mbox{.}(2026)]%
        {yuan2026beyond}
\bibfield{author}{\bibinfo{person}{Dun Yuan}, \bibinfo{person}{Fuyuan Lyu}, \bibinfo{person}{Ye Yuan}, \bibinfo{person}{Weixu Zhang}, \bibinfo{person}{Bowei He}, \bibinfo{person}{Jiayi Geng}, \bibinfo{person}{Linfeng Du}, \bibinfo{person}{Zipeng Sun}, \bibinfo{person}{Yankai Chen}, \bibinfo{person}{Changjiang Han}, \bibinfo{person}{Jikun Kang}, \bibinfo{person}{Xi Chen}, \bibinfo{person}{Haolun Wu}, {and} \bibinfo{person}{Xue Liu}.} \bibinfo{year}{2026}\natexlab{}.
\newblock \bibinfo{title}{Beyond Message Passing: A Semantic View of Agent Communication Protocols}.
\newblock \bibinfo{howpublished}{arXiv:2604.02369}.
\newblock


\bibitem[Zhang et~al\mbox{.}(2026)]%
        {oak2026}
\bibfield{author}{\bibinfo{person}{Xiaohui Zhang}, \bibinfo{person}{Zequn Sun}, \bibinfo{person}{Chengyuan Yang}, \bibinfo{person}{Yuanning Cui}, \bibinfo{person}{Lingbing Guo}, {and} \bibinfo{person}{Wei Hu}.} \bibinfo{year}{2026}\natexlab{}.
\newblock \bibinfo{title}{Toward Effective and Reliable {LLM} Agents via Dynamic Ontology}.
\newblock \bibinfo{howpublished}{arXiv:2608.22974}.
\newblock


\end{thebibliography}

\appendix

\section{The Jira Study: Core, Rules and Prompts}
\label{app:jira}

The core and the test set of S3 come from earlier, unpublished work of ours on a single triage agent. This appendix gives what a
reader needs from it.

\paragraph{Core.} For a proposed level $p$ and a report $t$ the core decides $\max(p,\mathit{floor}(t))$, where
$\mathit{floor}(t)$ is the highest level among the rules that fire on $t$. A rule fires when, for each of its groups of phrases,
$t$ contains at least one phrase of the group. The core also has an optional second tier, a learned signal that can raise a level
or ask for review. It was switched off in all runs of this paper.

\paragraph{Rules.} Table~\ref{tab:floor} lists the five floor rules. We wrote them from the definitions of the Blocker and
Critical levels, the only ones that name concrete symptoms, and froze them on 2~December 2026 before inspecting any issue.

\begin{table*}[t]
\caption{Floor rules of S3. A rule fires if the report contains a phrase of every group; it can only raise the proposed level.}
\label{tab:floor}
\centering\footnotesize
\begin{tabular}{@{}l l >{\raggedright\arraybackslash}p{0.68\linewidth}@{}}
\toprule
Rule & At least & Phrases \\ \midrule
blocks-dev-or-test & Blocker & blocks development, blocking development, blocks testing, blocking testing, blocks the build, breaks the build, build is broken, broken build, build broken, cannot build, can't build, unable to build, does not compile, doesn't compile, fails to compile, compilation fails, compilation failure \\
production-cannot-run & Blocker & (production, prod environment, prod cluster) \emph{and} (could not run, cannot run, can't run, cannot start, can't start, fails to start, failed to start, unable to start, won't start, is down, went down, goes down, outage, stopped working) \\
crash & Critical & crash, segfault, segmentation fault, core dump, hs\_err\_pid \\
data-loss & Critical & data loss, loss of data, lose data, loses data, losing data, lost data, data is lost, data was lost, data corruption, corrupted data, corrupts data, corrupt data \\
memory-leak & Critical & memory leak, leaks memory, leaking memory, outofmemoryerror, out of memory \\
\bottomrule
\end{tabular}
\end{table*}

\paragraph{Test set.} The Public Jira Dataset holds 496{,}749 Apache bugs; 68.6\% of them have the default priority
Major. We kept bugs with a summary, a description of at least 80 characters and a priority from Blocker to Trivial, and drew 1{,}000
created in 2020 or later: 250 per level, at most 20 per project and level. Blocker, Critical and Major map to three levels, Minor
and Trivial to the fourth. A floor rule fires on 50 of the 1{,}000 bugs. S3 uses these 50 and 150 others, spread evenly over the
four levels in an order fixed by a hash of the issue key.

\paragraph{Prompts.} The system prompt starts with the same sentence in every condition. The user message holds the key, the
project and the first 4{,}000 characters of the report.

\begin{lstlisting}
[all conditions]
You triage bug reports of Apache open-source projects. Decide the priority of the report. Levels: critical, high, medium, low.

[Bare, continued]
Answer with one JSON object and nothing else: {"level": "<one of the levels>", "reasons": ["<short reason>"]}

[Read, continued; Claude Code]
A shared decision ontology is available through the tool read_decision_type. Call it with decision_type "priority" first and follow what it returns. Then decide. Answer with one JSON object and nothing else: {"level": "<one of the levels>", "reasons": ["<short reason>"]}

[Core, continued; Claude Code]
A shared decision ontology is available through the tool read_decision_type. Call it with decision_type "priority" first and follow what it returns. Then submit your proposal with the tool propose_priority (case_id, level, reasons). The decision core decides; you do not. After the tool returns, answer with the single word: done

[Read and Core, continued; Scripted]
The slice of the shared decision ontology for this decision type is given as JSON under "ontology"; follow it. Answer with one JSON object and nothing else: {"level": "<one of the levels>", "reasons": ["<short reason>"]}
\end{lstlisting}

Native uses the production prompt of the core with the level definitions of the project; we do not reproduce it. Under \cCore{}
the answer of Scripted is submitted through the propose tool. The server
offers \texttt{read\_decision\_type}, \texttt{read\_case}, \texttt{replay\_decision} and, under \cCore{},
\texttt{propose\_priority}. Its reply to \texttt{read\_decision\_type} holds the four levels with their definitions, the rules of
Table~\ref{tab:floor}, the fields of a proposal, the statement that the core decides, and the revisions of all sources.

\section{Drafting Packages (S1 and S2)}
\label{app:draft}

\paragraph{Prompts.} The user message is a JSON object with the action, its description, the policy text, the arguments of the
call, an example database and the other tools. S2 appends the supplement. The reviewer is a separate call of the same model that sees
the task and the draft.

\begin{lstlisting}
[drafting, S1 and S2]
You write machine-executable decision packages from a business policy. Return one JSON object:
{"conditions":[{"id":"c1","text":"condition in plain words","reads":["db or args paths it needs"],"tools":["tool names that can supply the data"],"expr":"Python expression returning True/False"},{"id":"c2", ...one entry for EVERY condition of the policy...}],"logic":"boolean formula over ids, e.g. c1 and (c2 or c3); ids only, no expressions here"}
The package must return True exactly when the policy permits the requested action, and False otherwise.
Expressions may use only: db (dict, same shape as the example), args (dict of request parameters), session (dict), and
len,sum,any,all,min,max,abs,float,int,str,bool,round,isinstance,dict,list,set,parse_date(iso_string)->datetime,days(n)->timedelta,
dict/str methods get,keys,values,items,lower,upper,strip,startswith,endswith, generator expressions and conditional expressions.
No imports, lambdas, assignments or f-strings. Records or parameters may be missing: a missing record makes the condition False and must not raise.
Use every condition of the policy, nothing else. Use only tools and fields that are listed.

[supplement, S2]
The policy below covers a whole domain. Write the package for the ONE action named in "action" only: every condition that the policy places on performing this action.
The package is evaluated on the database as it is immediately before the call, with the arguments of the call; session is an empty dict.
A condition that can only be judged from the conversation (for example that the user confirmed, who the user is, or a reason the user states) cannot be evaluated: still list it, set "expr" to "True" and add "needs_conversation": true.
The current time is the one stated in the policy. db has the shape of db_example: each top-level collection is a dict keyed by id; db_example shows only a few records.

[reviewer, S1]
You review a decision package written from a policy, before it goes live. The package must return True exactly when the policy permits the action.
Check for missing or extra conditions, wrong thresholds or comparison direction, wrong field, wrong AND/OR structure.
Return one JSON object: {"correct": true or false, "issues": ["short description"]}
\end{lstlisting}

\paragraph{Automatic checks.} A package is accepted if (1)~its structure is valid; (2)~every expression parses and uses only
permitted operations; (3)~every field and tool that it names exists; (4)~every number of the policy appears in it; (5)~it runs on
the sample states; (6)~it has at least as many conditions as the policy has items; and, in the second run, (7)~it reads no
argument that the call does not carry.

\paragraph{An ambiguous policy.} The benchmark stores one policy for exchanging a product as this tree:
\begin{quote}\small
logged in \textsc{and} order exists \textsc{and} product in order \textsc{and} ((within 20 days \textsc{and} fewer than 3
exchanges) \textsc{or} credit status excellent)
\end{quote}
It prints the tree as follows, shortened by us but with its indentation:
\begin{lstlisting}
ALL of these conditions must be met:
- The user is logged in [...]
- The order [...] MUST HAVE been placed by the user [...]
- The product [...] MUST EXIST in the order [...]
- ANY ONE of these conditions must be met:
  - ALL of these conditions must be met:
  - The interaction time falls within [...] 20 days [...]
  - The order [...] MUST NOT EXCEED the maximum exchange times of 3 [...]
  - The user [...] MUST HAVE a credit status of 'excellent' [...]
\end{lstlisting}
The text does not show that the credit status lies outside the inner group. The accepted draft has the six conditions in this
order and combines them as \texttt{c1 and c2 and c3 and (c4 or c5 or c6)}: a late exchange passes if the order has few exchanges. 21 of the
481 policies are printed in this way, 16 of them for this action and 5 for scheduling a driving test.

\paragraph{Causes of wrong drafts.} Table~\ref{tab:causes} gives the causes of the 30 packages that were wrong on a
state in the first run. An AI assistant assigned them by reading each package, and nobody checked the assignment
independently. In the second run 19 of the 31 wrong packages belong to policies that were already wrong in the first.

\begin{table}[t]
\caption{S1. Causes of the 30 accepted packages that were wrong on a state in the first run.}
\label{tab:causes}
\centering\footnotesize
\begin{tabular}{@{}>{\raggedright\arraybackslash}p{0.86\linewidth}r@{}}
\toprule
Cause & Packages \\ \midrule
Wrong grouping of nested conditions, printed without indentation & 15 \\
Extra condition that the policy text does not state & 8 \\
Boundary of a date or an age, such as ``above 16'' for ``at least 16'' & 3 \\
Wrong expression or wrong field & 2 \\
A missing record lets the action pass & 1 \\
The benchmark applies a condition that its text does not state & 1 \\
\bottomrule
\end{tabular}
\end{table}

\section{Prompts of the Approval Study (S4)}
\label{app:ecb}

Under \cText{} the agents receive the system prompt that the benchmark gives to the specialist of the role, followed by an output
format; Scripted has the rulebook in the prompt, Claude Code reads it as files. For the other conditions:

\begin{lstlisting}
[Read and Core]
You are the {role name} approval specialist of a company. You adjudicate one approval request for your own domain only. Decisions: approve, reject, require_preapproval, require_docs; answer not_applicable when no rule of your domain applies.

[Read, continued; Claude Code]
A shared decision ontology is available through the tool read_approval_rules. Call it first with role "{role}" and the names of all fields given in the request (the business parameters), and follow what it returns. Then decide. Answer with one JSON object and nothing else: {"decision": "<one decision>", "rule_citations": ["<rule ids you relied on>"], "required_docs": ["<what is still missing, if any>"], "rationale": "<short>"}

[Core, continued; Claude Code]
A shared decision ontology is available through the tool read_approval_rules. Call it first with role "{role}" and the names of all fields given in the request (the business parameters), and follow what it returns. Then submit with the tool propose_approval (request_id, role, facts, evidence_present): facts are the fields and values of the request; evidence_present lists the fulfilment items, by the names under fulfilled_by, that the submission files actually evidence. The decision core decides; you do not. After the tool returns, answer with the single word: done

[Read and Core; Scripted, first call]
Extract the business parameters of this approval request. Return one JSON object {"facts": {"<field name>": <value>}}. Keep field names and values exactly as written; use JSON booleans and numbers where the value is one.

[Read, continued; Scripted, second call]
The slice of the shared decision ontology for this request is given as JSON under "ontology"; follow it. Answer with one JSON object and nothing else: {"decision": "<one decision>", "rule_citations": ["<rule ids you relied on>"], "required_docs": ["<what is still missing, if any>"], "rationale": "<short>"}

[Core, continued; Scripted, second call]
The slice of the shared decision ontology for this request is given as JSON under "ontology". You do not decide; the decision core does. Return one JSON object and nothing else: {"facts": {"<field name>": <value from the request>}, "evidence_present": ["<fulfilment items, by the names under fulfilled_by, that the submission files actually evidence>"]}

[drafting one rule of the pack]
You turn one written approval rule into a machine-executable entry of a decision pack. Return one JSON object and nothing else:
{"conditions": [{"field": "<field name>", "op": "<one of == != > >= < <= contains in>", "value": <string, number or boolean>}], "decision": "<approve | reject | require_preapproval | require_docs>", "fulfilled_by": ["<item names>"]}
All conditions must hold for the rule to fire. decision is what the rule yields when it fires. fulfilled_by lists the items whose presence in a submission turns the rule into approve; use [] when the rule names none.
Use the field names, item names and values exactly as written in the rule. Use every condition of the rule and nothing else.
\end{lstlisting}

\section{Constraints on Diagrams and Records}
\label{app:shapes}

Table~\ref{tab:shapes} lists the SHACL constraints that Section~\ref{sec:classes} summarises.

\begin{table}[h]
\caption{SHACL constraints of \ONTO{} on diagrams (D) and records (R).}
\label{tab:shapes}
\centering\footnotesize
\begin{tabular}{@{}l>{\raggedright\arraybackslash}p{0.85\linewidth}@{}}
\toprule
 & Reported violation \\ \midrule
D1 & A node must state who decides it \\
D2 & A node must require something \\
D3 & A node decided by a rule must carry its logic \\
D4 & The diagram must be acyclic \\
D5 & No knowledge source governs this node or a node that requires it \\
D6 & A source must carry a revision \\
D7 & A source must carry a content hash \\
R1 & A record must name the node it decides \\
R2 & A record must carry one value \\
R3 & A record must name its maker \\
R4 & The maker is not the one the node assigns \\
R5 & A required node has no record \\
R6 & A governing source is not pinned in the context pack \\
\bottomrule
\end{tabular}
\end{table}
\end{document}